\documentclass[journal]{IEEEtran}
\usepackage[left=1.43cm,right=1.43cm,top=1.8cm,bottom=4.21cm]{geometry}

\usepackage[algo2e]{algorithm2e} 
\usepackage{amsmath,amssymb,amsmath,amsfonts}
\usepackage{bm}
\usepackage{bbm}
\usepackage{graphicx}
\usepackage{cite}
\usepackage{epstopdf}
\usepackage{gensymb}
\usepackage{color}
\usepackage{lipsum}
\usepackage{float}
\usepackage[mathcal]{eucal}
\usepackage{subfiles}
\usepackage[T1]{fontenc}
\usepackage{siunitx}
\usepackage{balance}
\usepackage{tabulary}
\usepackage{epsfig,graphics,graphicx,amssymb,amstext,amsmath,algorithm,algorithmic,wrapfig,multirow}
\usepackage{array}
\usepackage{adjustbox}
\usepackage{ifthen}
\usepackage[dvipsnames]{xcolor}
\usepackage{placeins}
\usepackage{textcomp}
\usepackage[font=small]{caption}
\usepackage{flushend}
\usepackage{color, colortbl}
\usepackage{tabularx}
\usepackage{enumerate}
\usepackage{tikz}
\usepackage{pgfplots}
\usetikzlibrary{shapes,arrows}
\usepackage[utf8]{inputenc}
\usepackage{mathtools}
\usepackage{hyperref}
\hypersetup{
    colorlinks=true,
    linkcolor=black,
    filecolor=magenta,
    urlcolor=blue,
    citecolor=blue,
    }
\usepackage{xcolor}
\usetikzlibrary{chains,arrows,calc,positioning}
\usetikzlibrary{arrows.meta,fit,backgrounds,shapes.geometric,shapes.misc,shadows}
\usepackage{amssymb}% http://ctan.org/pkg/amssymb
\usepackage{pifont}% http://ctan.org/pkg/pifont
\usepackage{soul}
\soulregister\cite7
\usepackage{booktabs} % nice rules in tables
\usepackage{multirow}
\usepackage{enumitem}
\usepackage[normalem]{ulem}
\usepackage{dblfloatfix}
\usepackage{makecell}
\usepackage{amsthm}
\usepackage{comment}
\usepackage{filecontents}
\usepackage{bm}
\usepackage{bbm}
\usepackage{subcaption}
\newcommand{\bH}{\bm{H}}

\newtheoremstyle{mystyle}%                % Name
  {}%                                     % Space above
  {}%                                     % Space below
  {\itshape}%                             % Body font
  {}%                                     % Indent amount
  {\bfseries}%                            % Theorem head font
  {.}%                                    % Punctuation after theorem head
  { }%                                    % Space after theorem head, ' ', or \newline
  {}%                                     % Theorem head spec (can be left empty, meaning `normal')
\theoremstyle{mystyle}

\newlength \figwidth
\definecolor{bittersweet}{rgb}{1.0, 0.44, 0.37}
\definecolor{glaucous}{rgb}{0.38, 0.51, 0.71}
\definecolor{gainsboro}{rgb}{0.86, 0.86, 0.86}
\definecolor{babyblueeyes}{rgb}{0.63, 0.79, 0.95}
\definecolor{silver}{rgb}{0.75, 0.75, 0.75}
\definecolor{neoncarrot}{rgb}{1.0, 0.64, 0.26}
\definecolor{softgreen}{rgb}{0.55, 0.76, 0.56}
\definecolor{Gray}{gray}{0.9}
\definecolor{LightCyan}{rgb}{0.88,1,1}
\definecolor{BackgroundLightBlue}{rgb}{0.97,0.97,1}
\definecolor{BackgroundGray}{gray}{0.98}

\newcommand{\red}[1]{#1}
\makeatletter
\DeclareRobustCommand{\jrevon}{}

\makeatother
\newcommand{\jrev}[1]{{\jrevon#1}}
\makeatletter
\DeclareRobustCommand{\jnewon}{}
\makeatother
\newcommand{\jnew}[1]{{\jnewon#1}}


\newif\ifshowdel
\ifdefined\ShowDeletions \showdeltrue \fi

\makeatletter
\DeclareRobustCommand{\jchgon}{}
\makeatother
\newcommand{\jchg}[1]{{\jchgon#1}}

\soulregister{\red}{1}
\newcommand{\giobody}[1]{\hl{[Gio:] \red{#1}}}
\newcommand{\gio}[1]{%
  \ifmmode
    \text{\giobody{#1}}%
  \else
    \ifinner
      \giobody{#1}%
    \else
      \footnote{\giobody{#1}}%
    \fi
  \fi
}

\makeatletter

 \let\oldforeign@language\foreign@language
 \DeclareRobustCommand{\foreign@language}[1]{%
   \lowercase{\oldforeign@language{#1}}}

\def\nb0{{\mathbf{0}}}
\def\nb1{{\mathbf{1}}}

\makeatother

\IEEEoverridecommandlockouts

\begin{document}

\title{TempoWiMAE: Self-Supervised Spatiotemporal Representation Learning for Wireless Channels}

\author{
\IEEEauthorblockN{
Mina Khadem, Sina Beyraghi, and Giovanni Geraci
\thanks{M.~Khadem \emph{(email: mina.khadem@upf.edu)} and G.~Geraci \emph{(email: giovanni.geraci@upf.edu)} are with Universitat Pompeu Fabra, Spain.
S.~Beyraghi \emph{(email: mohammadsina.beyraghi@telefonica.com)} is with Telefónica and Universitat Pompeu Fabra, Spain.}
\thanks{This work was supported in part by the Spanish Research Agency through grants PID2024-156488OB-I00 and CEX2021-001195-M, by SNS JU Horizon Europe under Grant Agreements 101139161 (INSTINCT) and 101192369 (6G-MIRAI), and by AGAUR.}
}
\thanks{The training and evaluation code for TempoWiMAE is available at \url{https://github.com/Mina-Khadem/TempoWiMAE-v2}.}}

\maketitle

\begin{abstract}
We present TempoWiMAE, a self-supervised foundation model
for dynamic channel state information (CSI), designed to
capture the temporal evolution and spatial structure of
wireless channels through bias-factored space-time attention,
geometry-aware tubelet tokenization, and channel dynamics-aware pretraining. The proposed attention bias alternates temporal and spatial-frequency attention across Transformer layers, enabling a controlled comparison with joint attention under identical parameterization. Geometry-aware tokenization preserves local phase relationships across antenna dimensions, while the proposed pretraining loss encourages the encoder to capture temporal channel correlations and persistent propagation characteristics. Our ablations show that the benefits of factored attention are most pronounced when prediction crosses a temporal-token boundary, with complementary gains from factored positional encoding and temporal masking. Under matched pretraining, TempoWiMAE reduces normalized mean-squared error (NMSE) by $48-86\%$ in channel estimation and $39-97\%$ in channel prediction compared with external pretrained baselines. Cross-frequency beam prediction Top-1 accuracy improves by up to $7.3\%$ (relative), and localization error drops by up to $25\%$. Across all tasks, inference latency is $70-91\%$ lower than that of the more computationally demanding baseline. The learned representations further generalize to unseen propagation environments, antenna configurations, and temporal sampling intervals without encoder fine-tuning.
\end{abstract}


\section{Introduction}
\label{sec:introduction}

Most deep learning (DL) solutions for wireless communications are task- and scenario-specific~\cite{soltani2019deep, kim2020massive,aboushehada2026autoencoderbasedcsicompressionwifi}, limiting reuse when the task or deployment changes. Foundation models instead learn reusable representations from unlabeled data. Masked autoencoders (MAEs) reconstruct deliberately hidden inputs~\cite{he2022mae}, and VideoMAE extends this principle to temporal data through tubelet tokenization and structured masking~\cite{tong2022videomae}. For wireless channels, such representations should capture both the spatial-frequency structure of channel state information (CSI) and its evolution under mobility, scattering, and Doppler.

\subsection{Motivation and Related Work}
Early wireless foundation models primarily operate on individual CSI snapshots. LWM~\cite{alikhani2025lwm} introduces masked pretraining, while ContraWiMAE~\cite{guler2025contrawimae}, SPA-MAE~\cite{chen2026spamae}, CSI-CLIP/CSI-CLIP++~\cite{jiang2025csiclip,jiang2026csiclippp}, and LWLM~\cite{pan2025lwlm} introduce contrastive, physics-guided, or complementary self-supervised objectives. CSI-MAE~\cite{jiang2026csimaejiang} reconstructs real and imaginary CSI components, while WiMamba~\cite{raviv2026wimamba} and BERT4MIMO~\cite{catak2025bert4mimo} explore alternative backbones. These models do not explicitly pretrain on sequences of successive CSI snapshots.

Other models incorporate temporal structure within OFDM grids or frames. PilotWiMAE~\cite{guler2026pilotwimae} separates temporal and space-frequency processing of sparse, noisy pilots; AirFM-DDA~\cite{bian2026airfm}, SpikeWFM~\cite{jing2026spikewfm}, and Filter-and-Attend~\cite{wang2025filterattend} address domain-specific representations, processing, or CSI refinement. Their temporal organization differs from the evolution of successive CSI snapshots.

Sequence-based models include WiFo~\cite{liu2025wifo}, which uses joint space-time-frequency masked pretraining. Extensions address denoising and expert routing~\cite{liu2026wifo2}, heterogeneous CSI~\cite{zhang2026hetercsi}, adaptive positional encoding~\cite{zhang2026adaptrope}, and distillation~\cite{zhang2025tinywifo}. LWM-Temporal~\cite{alikhani2026lwmtemporal} uses sparse spatio-temporal attention over physically motivated neighborhoods. Other approaches use causal attention, state-space modeling, token merging, or explicit temporal embeddings~\cite{yang2025wirelessgpt,yang2026comhymba,wang2026consisformer,zhao2026csibert2}, while recent work explores physics equivariance and spatial-temporal correlations~\cite{wang2026physeq,banerjee2025maeapplicability}.

The closest approaches, WiFo, LWM-Temporal, and PilotWiMAE, do not simultaneously isolate attention topology and assess the temporal information retained by a frozen encoder. WiFo predicts through its decoder~\cite{liu2025wifo}, LWM-Temporal evaluates prediction after fine-tuning~\cite{alikhani2026lwmtemporal}, and PilotWiMAE compares joint and factorized attention within an OFDM grid~\cite{guler2026pilotwimae}. Moreover, changing attention, tokenization, masking, and positional encoding together obscures the individual effect of attention topology. Existing evaluations also leave open how frozen representations behave as the observation history and prediction horizon vary, particularly when the target lies within an observed temporal tubelet versus an entirely future tubelet.

Beyond attention, conventional antenna-axis tokenization may neglect physical array geometry, while masked reconstruction alone does not explicitly distinguish channel variation from persistent propagation characteristics. These gaps motivate the joint study of tokenization, attention, and pretraining objectives.

\subsection{Methodology and Contributions}
We introduce TempoWiMAE, a self-supervised foundation model for time-varying CSI, and assess the information retained by its pretrained encoder. Our contributions are:
\begin{enumerate}
\item \textit{Geometry-aware tubelet tokenization.} A fixed antenna permutation preserves local phase relationships along both planar-array dimensions without increasing token count or trainable parameters.
\item \textit{Parameter-matched factored space-time attention.} A fixed bias alternates temporal and spatial-frequency interactions, accommodates arbitrary visible-token subsets, and enables a controlled comparison with joint attention.
\item \textit{Channel dynamics-aware pretraining.} Multi-lag channel correlation and cross-temporal contrastive learning complement masked reconstruction by capturing channel variation and persistent propagation characteristics, without additional downstream inference cost.
\item \textit{Systematic architectural and pretraining ablations.} We isolate attention topology, positional encoding, and masking effects, identifying the benefits of factored attention at temporal-token boundaries and temporal masking.
\item \textit{Systematic evaluation of spatiotemporal representations.} We design four downstream tasks to assess frozen representations across observation lengths, prediction horizons, and labeled-data budgets, and evaluate inference efficiency, model scaling, and transferability.
\end{enumerate}

\section{TempoWiMAE Architecture and Pretraining}
\label{sec:proposed_model}
\label{sec:method}

\begin{figure*}[t]
    \centering
    \IfFileExists{Figures/fig_overview_v3.pdf}{\includegraphics[width=\textwidth]{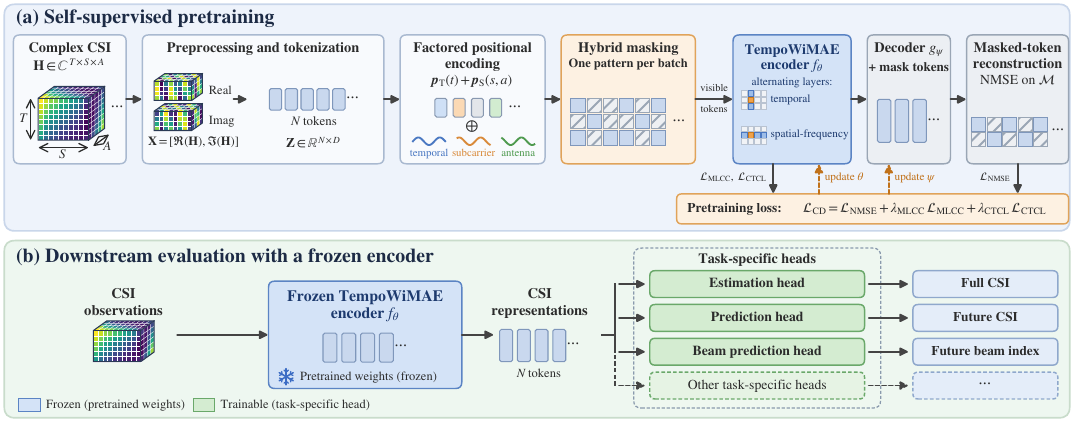}}{\fbox{\parbox[c][18mm][c]{0.85\linewidth}{\centering Figure image not embedded}}}
    \caption{ Overview of TempoWiMAE. (a) Self-supervised pretraining with spatiotemporal
    tokenization, hybrid masking, and channel dynamics-aware
    pretraining. (b) Downstream evaluation using a frozen encoder
    and task-specific heads.}
    \label{fig:tempowimae_overview}
\end{figure*}

TempoWiMAE is an asymmetric masked autoencoder for
sequences of complex-valued CSI. Following the VideoMAE
design~\cite{tong2022videomae}, the encoder processes only
visible tubelets, while a lightweight decoder reconstructs
the masked ones.
After pretraining, the decoder is discarded, and the encoder is kept frozen for downstream evaluation. Fig.~\ref{fig:tempowimae_overview} illustrates the overall framework.

\subsection{Complex CSI Input Representation}

We represent a sequence of CSI snapshots collected over \(T\) time instances by the channel tensor
\(\bH \in \mathbb{C}^{T \times S \times A}\), where \(S\) and \(A\) denote the numbers of subcarriers and antenna elements, respectively. To process the complex-valued channel with a real-valued neural network, we represent its real and imaginary components as
\begin{equation}
\label{eq:real_imag}
\bm{X}
=
\begin{bmatrix}
\operatorname{Re}(\bH) \\
\operatorname{Im}(\bH)
\end{bmatrix}
\in \mathbb{R}^{2 \times T \times S \times A}.
\end{equation}

\subsection{Geometry-Aware Tubelet Tokenization}
\label{subsec:tokenization}

The CSI tensor is partitioned into three-dimensional tubelets 
of size \(p_t \times p_s \times p_a\), spanning \(p_t\) time 
instances, \(p_s\) subcarriers, and \(p_a\) antenna elements. 
The resulting number of tubelets is
\begin{equation}
N =
\frac{T}{p_t}
\frac{S}{p_s}
\frac{A}{p_a}.
\end{equation}

Each tubelet, including its real and imaginary components, 
is mapped by a 3-D convolutional projection to a token 
vector \(\bm{z}_n \in \mathbb{R}^{D}\). Collecting all 
\(N\) token vectors gives the embedding matrix
\begin{equation}
\bm{Z} =
\operatorname{PatchEmbed}(\bm{X})
\in \mathbb{R}^{N \times D}.
\end{equation}

Each token therefore represents a local region of the CSI 
sequence across the temporal, subcarrier, and antenna 
dimensions.

For planar antenna arrays, the spatial signature of a 
propagation path depends on the phase progression along 
both array dimensions. The choice of antenna elements within 
a tubelet is therefore relevant to the spatial information 
available at the embedding stage. Consider a $4\times8$ 
planar array with antenna indexing $a=4c+r$, where 
$c\in\{0,\ldots,7\}$ and $r\in\{0,\ldots,3\}$ denote the 
column and row indices, respectively. 
With $p_a=4$, conventional sequential antenna grouping
assigns four consecutive antenna elements to each tubelet,
corresponding to one column of the array.
Vertical phase differences are thus available within a 
tubelet, while horizontal phase differences span multiple 
tokens.

To account for both array dimensions within each tubelet, 
we introduce geometry-aware tubelet tokenization in 
TempoWiMAE. Before the convolutional projection, the 
antenna elements are reordered through a fixed permutation 
such that each group of four elements forms a $2\times2$ 
sub-array:
\begin{equation}
\mathcal{A}_{c',r'}=
\{(2c'{+}i,\,2r'{+}j)\,:\,i,j\in\{0,1\}\},
\label{eq:c05_subarray}
\end{equation}
where $c'\in\{0,\ldots,3\}$ and $r'\in\{0,1\}$ denote 
the sub-array coordinates.

Fig.~\ref{fig:tokenization} illustrates the proposed geometry-aware tokenization and embedding process. The $2\times2$ grouping provides the convolutional 
projection with phase differences along both array dimensions 
without changing the tubelet size, number of tokens, or 
trainable parameter count. The antenna component of the 
positional encoding in Section~\ref{subsec:positional_encoding} 
is correspondingly decomposed along $c'$ and $r'$. For tasks 
that reconstruct CSI, the inverse permutation restores the 
original antenna ordering.

\definecolor{tokBlue}{HTML}{3978C6}
\definecolor{tokMagenta}{HTML}{BD398E}
\definecolor{tokGray}{HTML}{78899F}
\newsavebox{\labelbox}
\newcommand{\FitLabel}[2]{\sbox{\labelbox}{#2}%
  \ifdim\wd\labelbox>#1\resizebox{#1}{!}{\usebox{\labelbox}}\else\usebox{\labelbox}\fi}
\newsavebox{\figtokbox}
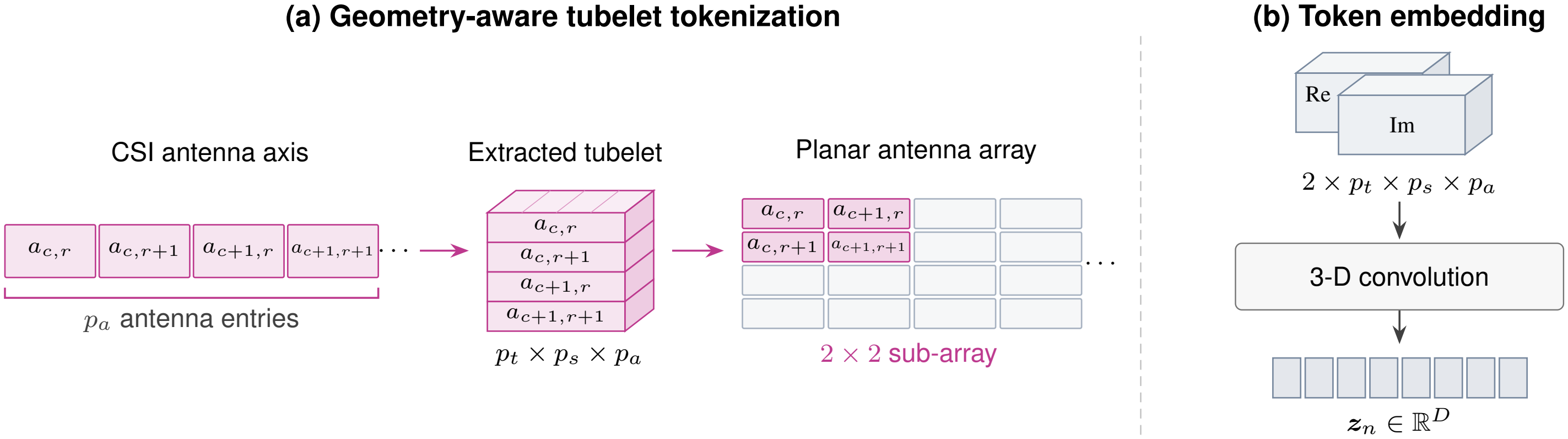
\begin{figure*}[!t]
\centering
\begin{lrbox}{\figtokbox}%
\begin{tikzpicture}[x=1cm,y=1cm,>=Stealth,font=\sffamily\footnotesize,
  title/.style={font=\sffamily\small\bfseries,align=center},
  note/.style={font=\sffamily\footnotesize,align=center,inner sep=1pt},
  lab/.style={font=\scriptsize,inner sep=0pt},
  flow/.style={->,line width=.6pt},
  boxline/.style={line width=.45pt}]
\node[title] at (6.2,5.30) {(a) Geometry-aware tubelet tokenization};
\node[title] at (15.25,5.30) {(b) Token embedding};
\draw[black!25,densely dashed] (12.45,.80)--(12.45,5.11);
\node[note] at (2.38,3.86) {CSI antenna axis};
\node[note] at (6.22,3.86) {Extracted tubelet};
\node[note] at (10.02,3.86) {Planar antenna array};
\newcommand{\TokenRow}[8]{%
  \begin{scope}[shift={(0,#1)}]
    \node[anchor=west,font=\sffamily\footnotesize\bfseries,text=#2,inner sep=0pt] at (.16,1.66) {#3};
    \foreach \idx/\coord in {0/#4,1/#5,2/#6,3/#7}{%
      \pgfmathsetmacro{\xx}{.16+1.02*\idx}
      \draw[boxline,draw=#2,fill=#2!13,rounded corners=.5pt] (\xx,.65) rectangle ++(.98,.57);
      \node[lab] at ({\xx+.49},.935) {\FitLabel{.91cm}{$a_{\coord}$}};
    }
    \node[note] at (4.39,.935) {$\cdots$};
    \draw[#2,line width=.6pt] (.16,.54)--(.16,.43)--(4.20,.43)--(4.20,.54);
    \node[note,text=black!75] at (2.18,.19) {$p_a$ antenna entries};
    \draw[flow,#2] (4.65,.94)--(5.18,.94);
    \foreach \idx/\coord in {0/#4,1/#5,2/#6,3/#7}{%
      \pgfmathsetmacro{\yy}{1.35-.32*\idx}
      \filldraw[boxline,draw=#2,fill=#2!13] (5.38,{\yy-.32}) rectangle (6.87,\yy);
      \filldraw[boxline,draw=#2,fill=#2!26] (6.87,{\yy-.32})--++(.31,.24)--++(0,.32)--(6.87,\yy)--cycle;
      \node[lab] at (6.125,{\yy-.16}) {$a_{\coord}$};
    }
    \filldraw[boxline,draw=#2,fill=#2!9] (5.38,1.35)--(5.69,1.59)--(7.18,1.59)--(6.87,1.35)--cycle;
    \foreach \j in {1,2,3}{\draw[#2!55,line width=.25pt] ({5.38+.3725*\j},1.35)--++(.31,.24);}
    \node[note] at (6.27,-.19) {$p_t\times p_s\times p_a$};
    \draw[flow,#2] (7.38,.94)--(7.94,.94);
    \foreach \cc in {0,...,3}{\foreach \rr in {0,...,3}{%
      \pgfmathsetmacro{\xx}{8.14+.93*\cc}
      \pgfmathsetmacro{\yy}{1.50-.36*\rr}
      \pgfmathtruncatemacro{\selected}{ifthenelse(#8==0,\cc==0,(\cc<2)&&(\rr<2))}
      \ifnum\selected=1
        \draw[boxline,draw=#2,fill=#2!20,rounded corners=.5pt] (\xx,{\yy-.32}) rectangle ++(.88,.32);
        \ifnum\cc=0 \def\col{c}\else\def\col{c+1}\fi
        \ifnum\rr=0 \def\row{r}\else\edef\row{r+\rr}\fi
        \node[lab] at ({\xx+.44},{\yy-.16}) {\FitLabel{.82cm}{$a_{\col,\row}$}};
      \else
        \draw[boxline,draw=tokGray!65,fill=tokGray!7,rounded corners=.5pt] (\xx,{\yy-.32}) rectangle ++(.88,.32);
      \fi
    }}
    \node[note] at (12.04,.80) {$\cdots$};
    \ifnum#8=0
      \node[note,text=#2] at (9.94,-.19) {Column-wise grouping};
    \else
      \node[note,text=#2] at (9.94,-.19) {$2\times2$ sub-array};
    \fi
  \end{scope}%
}
\TokenRow{1.85}{tokMagenta}{}{{c,r}}{{c,r+1}}{{c+1,r}}{{c+1,r+1}}{1}
\begin{scope}[shift={(14.13,3.83)}]
  \foreach \dx/\dy/\txt in {0/.24/Re,.46/0/Im}{%
    \begin{scope}[shift={(\dx,\dy)}]
      \filldraw[draw=tokGray,fill=tokGray!13,boxline] (0,0) rectangle (1.37,.64);
      \filldraw[draw=tokGray,fill=tokGray!23,boxline] (1.37,0)--++(.29,.22)--++(0,.64)--(1.37,.64)--cycle;
      \filldraw[draw=tokGray,fill=tokGray!8,boxline] (0,.64)--++(.29,.22)--++(1.37,0)--(1.37,.64)--cycle;
      \node[lab] at (.69,.32) {\txt};
    \end{scope}
  }
\node[lab] at (.24,.65) {Re};
\end{scope}
\node[note] at (15.25,3.51) {$2\times p_t\times p_s\times p_a$};
\draw[flow,black!75] (15.25,3.32)--(15.25,2.91);
\node[draw=black!55,fill=black!3,rounded corners=2pt,minimum width=3.55cm,minimum height=.72cm,align=center] (conv) at (15.25,2.51) {3-D convolution};
\draw[flow,black!75] (conv.south)--(15.25,1.78);
\foreach \i in {0,...,7}{\draw[boxline,draw=tokGray,fill=tokGray!20] ({13.88+.35*\i},1.20) rectangle ++(.30,.43);}
\node[note] at (15.25,.95) {$\bm z_n\in\mathbb R^D$};
\end{tikzpicture}%
\end{lrbox}%
\resizebox{\textwidth}{!}{\usebox{\figtokbox}}
\caption{
Geometry-aware tubelet tokenization.
Each tubelet spans $p_t$ snapshots, $p_s$ subcarriers,
and $p_a$ antenna elements grouped into a $2\times2$
sub-array. The real and imaginary components of each
tubelet are jointly projected into a $D$-dimensional
token using a 3-D convolution.}
\label{fig:tokenization}
\end{figure*}

\subsection{Factored Positional Encoding}
\label{subsec:positional_encoding}

Each token is associated with a position in the CSI grid. We use a factored positional encoding to distinguish the temporal coordinate of a token from its spatial-frequency position within a CSI snapshot. This encoding is added to the token embedding. For a token at grid position \((t,s,a)\), the positional encoding is
\begin{equation}
    \bm{p}(t,s,a)
    =
    \bm{p}_{\scriptscriptstyle \mathrm{T}}(t)
    +
    \bm{p}_{\scriptscriptstyle \mathrm{S}}(s,a),
\end{equation}
where
\(\bm{p}_{\scriptscriptstyle \mathrm{T}}(t) \in \mathbb{R}^{D}\)
and
\(\bm{p}_{\scriptscriptstyle \mathrm{S}}(s,a) \in \mathbb{R}^{D}\)
denote the temporal and spatial-frequency positional vectors, respectively. The latter jointly encodes the subcarrier and antenna coordinates. We encode these coordinates using fixed sinusoidal functions, which map each position to a \(D\)-dimensional vector without introducing additional trainable parameters.

Let
\(\bm{P} \in \mathbb{R}^{N \times D}\)
denote the matrix containing the positional encodings of all tokens. The input to the Transformer is then
\begin{equation}
    \bm{Z}_0
    =
    \bm{Z}
    +
    \bm{P}
    \in \mathbb{R}^{N \times D}.
\end{equation}
This factorization preserves the distinction between temporal and spatial-frequency position, consistent with the two attention scopes introduced in Section~\ref{subsec:factored_attention}.

\begin{figure}[!t]
    \centering
    \adjustbox{max width=\columnwidth}{%
    \begin{tikzpicture}[
        >=Stealth, font=\footnotesize,
        cell/.style={draw=black!55, line width=0.5pt, minimum width=14mm,
                     minimum height=4.4mm, inner sep=1pt, align=center},
        J/.style={cell, fill=silver!30},
        T/.style={cell, fill=glaucous!35},
        S/.style={cell, fill=softgreen!45},
        zcell/.style={draw=black!55, line width=0.5pt, minimum width=36mm,
                      minimum height=4.6mm, inner sep=1.5pt, align=center, fill=white},
        io/.style={font=\scriptsize, align=center},
        lbl/.style={font=\footnotesize\bfseries, align=center},
        flow/.style={->, line width=0.7pt, draw=black!70},
        zoom/.style={draw=black!50, densely dashed, line width=0.45pt}
    ]
    \foreach \x/\name/\encsched/\decsched in {
        0/{joint attention}/{J,J,J,J,J,J}/{J,J,J,J},
        2.2/{TempoWiMAE}/{T,S,T,S,T,S}/{T,S,T,S}}{
        \node[lbl] at (\x, 5.7) {\name};
        \foreach [count=\i from 0] \c in \encsched {
            \node[\c] (e\c\i) at (\x, {\i*0.5}) {\c};
        }
        \foreach [count=\i from 0] \c in \decsched {
            \node[\c] at (\x, {3.3 + \i*0.5}) {\c};
        }
        \draw[flow] (\x, -0.75) -- (\x, -0.24);
        \draw[flow] (\x, 2.74) -- (\x, 3.06);
        \draw[flow] (\x, 5.02) -- (\x, 5.4);
    }
    \node[io] at (1.1, -0.95) {visible tokens in};
    \node[io, rotate=90, anchor=center, align=center] at (-1.25, 1.25) {\textbf{encoder}\\(visible tokens)};
    \node[io, rotate=90, anchor=center, align=center] at (-1.25, 4.05) {\textbf{decoder}\\($+$ mask tokens)};
    \node[draw=black!80, line width=1.0pt, minimum width=14mm, minimum height=4.4mm, inner sep=0pt] (sel) at (2.2, 1.0) {};
    \node[draw=black!40, rounded corners=2pt, fill=black!3, minimum width=46mm, minimum height=60mm, anchor=south west] (zp) at (3.6, -0.6) {};
    \draw[zoom] (sel.north east) -- (zp.north west);
    \draw[zoom] (sel.south east) -- (zp.south west);
    \node[font=\scriptsize\bfseries, anchor=north, align=center] at (5.9, 5.3) {zoom: one temporal block};
    \node[zcell] (z6) at (5.9, 4.3) {$\oplus$ residual};
    \node[zcell] (z5) at (5.9, 3.75) {MLP ($\times 2$)};
    \node[zcell] (z4) at (5.9, 3.2) {LayerNorm};
    \node[zcell] (z3) at (5.9, 2.65) {$\oplus$ residual};
    \node[zcell, fill=glaucous!20, minimum height=7.6mm] (z2) at (5.9, 1.95)
        {MHSA $+$ bias $\mathbf{B}_{\mathrm{T}}$\\[-1pt]
         {\scriptsize $\mathrm{softmax}\!\big(\mathbf{Q}\mathbf{K}^{\!\top}\!/\sqrt{d_h}+\mathbf{B}_{\mathrm{T}}\big)\mathbf{V}$}};
    \node[zcell] (z1) at (5.9, 1.25) {LayerNorm};
    \draw[flow] (5.9, 0.78) -- (z1); \draw[flow] (z1) -- (z2); \draw[flow] (z2) -- (z3);
    \draw[flow] (z3) -- (z4); \draw[flow] (z4) -- (z5); \draw[flow] (z5) -- (z6);
    \draw[flow] (z6) -- (5.9, 4.75);
    \foreach \r in {0,1,2} {\foreach \cc in {0,1,2,3} {
        \ifthenelse{\r=1 \AND \cc=1}
            {\fill[orange!80, draw=orange!60!black, line width=0.3pt] ({3.85+\cc*0.26}, {-0.2+\r*0.26}) rectangle ++(0.22, 0.22);}
            {\ifthenelse{\cc=1}
                {\fill[glaucous!60, draw=glaucous!80!black, line width=0.3pt] ({3.85+\cc*0.26}, {-0.2+\r*0.26}) rectangle ++(0.22, 0.22);}
                {\fill[black!8, draw=black!30, line width=0.3pt] ({3.85+\cc*0.26}, {-0.2+\r*0.26}) rectangle ++(0.22, 0.22);}}
    }}
    \node[io, anchor=west, align=left, inner sep=0pt] at (5.05, 0.17)
        {$\mathbf{B}_{\mathrm{T}}$: same cell, all times\\[-1pt] $\mathbf{B}_{\mathrm{S}}$: same snapshot (S blocks)};
    \end{tikzpicture}%
    }
    \caption{Joint and bias-factored attention in TempoWiMAE. \(J\), \(T\), and \(S\) denote joint, temporal, and spatial-frequency attention, respectively. The inset shows how the fixed bias \(\bm{B}_{\mathrm{T}}\) restricts a query to the same subcarrier-antenna cell across time. The two schedules share the same parameters and differ only in the applied attention bias.}
    \label{fig:layer_schedules}
\end{figure}
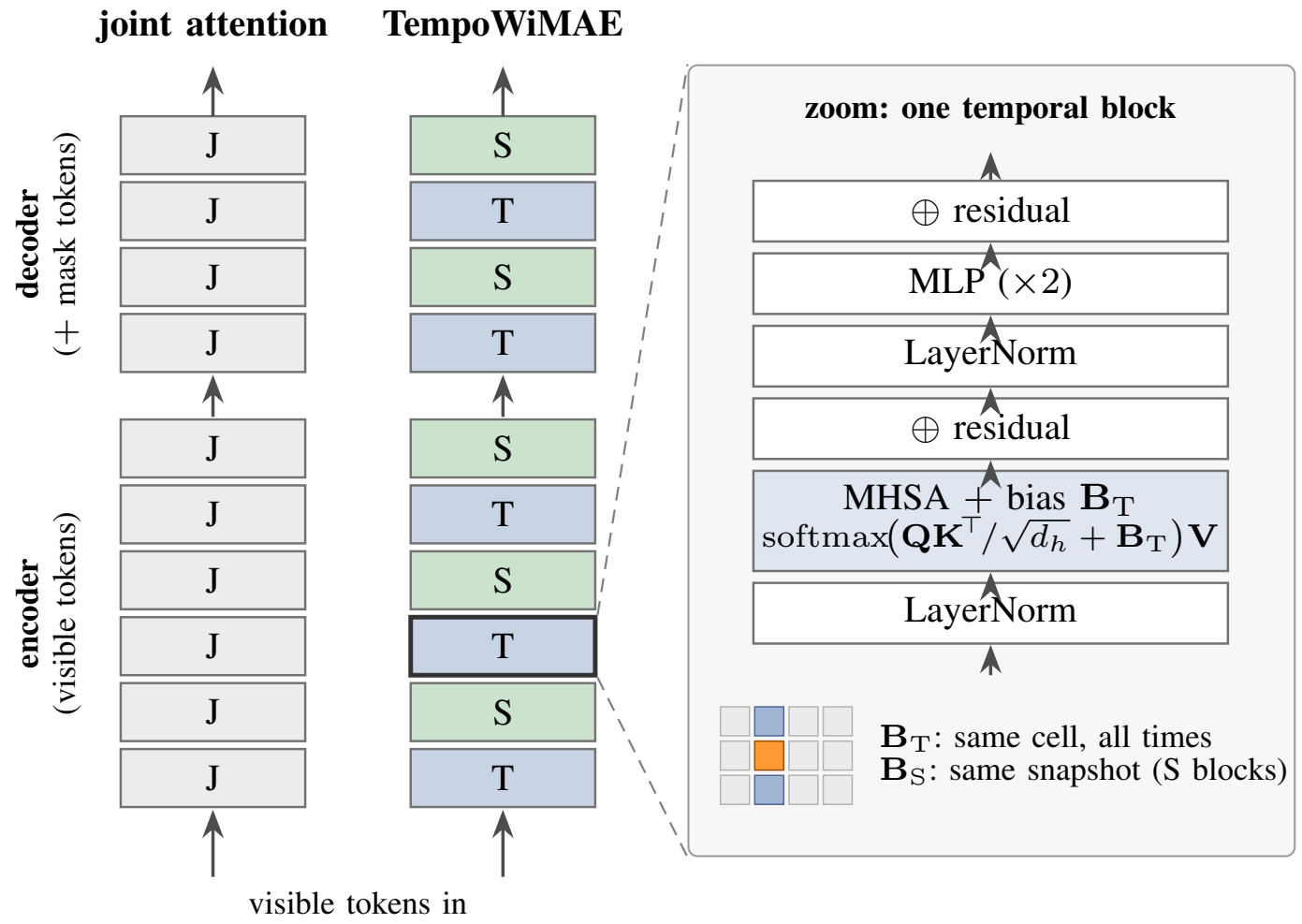

\subsection{Factored Space-time Attention}
\label{subsec:factored_attention}

In joint attention, every visible token can interact with every other visible token, so temporal and subcarrier-antenna interactions are modeled together. TempoWiMAE separates them across successive Transformer layers: temporal layers connect the same subcarrier-antenna position across time, while spatial frequency layers connect tokens within the same time step across the subcarrier-antenna grid. The MHSA parameterization is unchanged, so removing the connectivity restriction recovers joint attention with the same attention parameters, providing a direct control for studying the effect of attention topology.

We implement these connectivity constraints through a fixed additive bias applied to the pre-softmax MHSA scores. Let $\bm{Q}$, $\bm{K}$, and $\bm{V}$ denote the query, key, and value matrices of one attention head, respectively. For attention scope $c$, the corresponding pre-softmax score matrix is
\begin{equation}
\bm{S}^{(c)}
=
\frac{\bm{Q}\bm{K}^{\top}}{\sqrt{d_h}}
+
\bm{B}_c,
\end{equation}
where $d_h$ denotes the dimension of one attention head and
$c\in\{\mathrm{T},\mathrm{S}\}$ denotes temporal or spatial-frequency attention, respectively. The fixed bias matrix $\bm{B}_c$ is defined such that its $(i,j)$-th entry is zero for allowed token pairs and $-\infty$ otherwise. For temporal attention, a pair is allowed when the two tokens share the same subcarrier--antenna coordinates, i.e., $(s_i,a_i)=(s_j,a_j)$. For spatial-frequency attention, a pair is allowed when the tokens share the same temporal coordinate, i.e., $t_i=t_j$. The resulting attention output is
\begin{equation}
\operatorname{Attn}^{(c)}(\bm{Q},\bm{K},\bm{V})
=
\operatorname{softmax}\!\left(\bm{S}^{(c)}\right)\bm{V}.
\end{equation}

Assigning $(-\infty)$ to a token pair sets its attention weight to zero after the softmax, thereby enforcing the desired attention connectivity. 

The attention bias is constructed directly from the positions of the visible tokens, allowing the same formulation to operate on any subset produced by the masking patterns in Section~\ref{subsec:masking}, including random masking. This flexibility is not always available in axis-factorized schemes that assume a complete temporal or spatial grid, since randomly removed tokens break that regular structure~\cite{bertasius2021timesformer,arnab2021vivit}. 

Fig.~\ref{fig:layer_schedules} illustrates how the fixed attention bias produces alternating temporal and spatial-frequency connectivity in TempoWiMAE, alongside the joint-attention configuration used for comparison.

\subsection{Channel Dynamics-Aware Pretraining}
\label{subsec:c05}

TempoWiMAE is pretrained using three complementary
objectives: masked CSI reconstruction, multi-lag channel
correlation, and cross-temporal contrastive learning.
While masked reconstruction encourages the encoder to
exploit correlations across the CSI dimensions, the two
additional objectives explicitly account for temporal
channel variation and propagation characteristics that
persist over time. The combined pretraining loss is
defined as
\begin{equation}
\mathcal{L}_{\mathrm{CD}}
=
\mathcal{L}_{\mathrm{NMSE}}
+\lambda_{\mathrm{MLCC}}\,\mathcal{L}_{\mathrm{MLCC}}
+\lambda_{\mathrm{CTCL}}\,\mathcal{L}_{\mathrm{CTCL}},
\label{eq:c05_loss}
\end{equation}
where $\lambda_{\mathrm{MLCC}}$ and
$\lambda_{\mathrm{CTCL}}$ are weighting coefficients
set to $0.5$ and $0.1$, respectively.

\subsubsection{CSI-Specific Masking and Reconstruction}
\label{subsec:masking}

\begin{figure}[!t]
    \centering
    \IfFileExists{Figures/fig_masking3d_conf.pdf}{\includegraphics[width=\columnwidth,trim=35 0 35 0,clip]
    {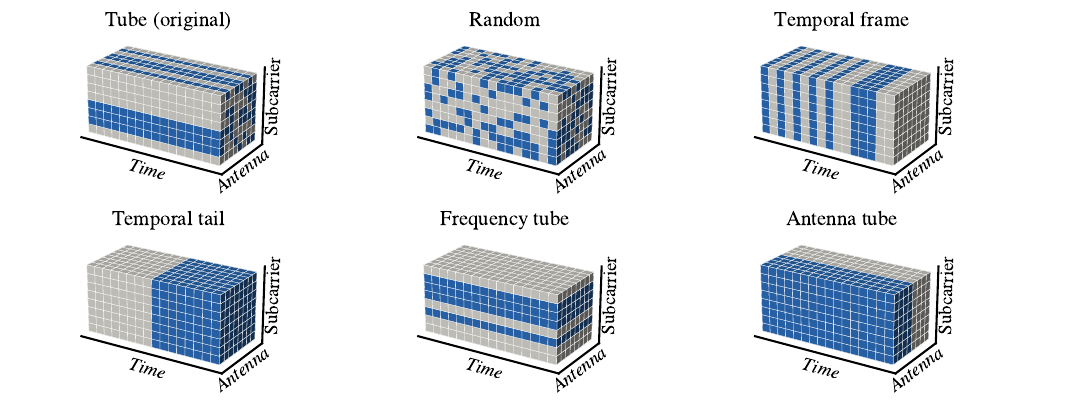}}{\fbox{\parbox[c][18mm][c]{0.85\linewidth}{\centering Figure image not embedded}}}
    \caption{Six masking patterns used in the hybrid
    masking strategy. Blue regions are masked, and gray
    regions remain visible.}
    \label{fig:mask_patterns_3d}
\end{figure}

CSI exhibits correlation across the temporal, frequency,
and antenna dimensions, so the structure of the masked
region determines what information remains available
for reconstruction. We consider six masking patterns
over the token grid: \textit{random} masking removes
individual tokens; \textit{tube} masking removes selected
subcarrier--antenna cells across token times;
\textit{frequency-tube} and \textit{antenna-tube} masking
remove regions along the corresponding axes;
\textit{temporal-frame} masking removes complete
token-time slices; and \textit{temporal-tail} masking
removes a contiguous segment from the end of the sequence
(Fig.~\ref{fig:mask_patterns_3d}).

The hybrid masking strategy selects one of the six
patterns per batch, applying it to all samples with a
common mask ratio of $0.60$. The selection weights are
$0.50$ for temporal-frame, $0.20$ for random, $0.15$
for temporal-tail, and $0.05$ for each remaining pattern,
as motivated by the ablation results in
Section~\ref{subsec:ablations}.

Let $\mathcal{V}$ and $\mathcal{M}$ denote the sets of
visible and masked token indices, respectively.
Only the visible tokens, together with their positional
encodings, are passed to the encoder:
\begin{equation}
\bm{Z}_{\mathcal{V}}
=
\bm{Z}_0[\mathcal{V},:]
\in\mathbb{R}^{|\mathcal{V}|\times D},
\end{equation}
where $\bm{Z}_0[\mathcal{V},:]$ denotes the submatrix
of $\bm{Z}_0$ containing the rows indexed by
$\mathcal{V}$.

The corresponding encoder representations are
\begin{equation}
\bm{E}_{\mathcal{V}}
=
f_{\theta}(\bm{Z}_{\mathcal{V}}),
\end{equation}
where $f_{\theta}$ denotes the TempoWiMAE encoder.

The encoded visible tokens are combined with learned mask tokens inserted at the masked positions and passed to the decoder:
\begin{equation}
\hat{\bm{Y}}_{\mathcal{M}}
=
g_{\psi}(\bm{E}_{\mathcal{V}},\mathcal{M}),
\end{equation}
where $g_{\psi}$ denotes the decoder. The reconstruction
loss is computed over the masked tubelets as
\begin{equation}
\mathcal{L}_{\mathrm{NMSE}}
=
\frac{
\sum_{i\in\mathcal{M}}
\|\hat{\bm{y}}_i-\bm{y}_i\|_2^2
}{
\sum_{i\in\mathcal{M}}
\|\bm{y}_i\|_2^2
},
\end{equation}
where $\bm{y}_i$ and $\hat{\bm{y}}_i$ denote the target
and reconstructed tubelets, respectively. Each target
tubelet is normalized before the reconstruction loss
is computed.

\subsubsection{Multi-Lag Channel Correlation}

Channel aging arises from variations in the wireless
channel over time. As the temporal separation increases,
a beamforming vector designed from an earlier channel
observation may become less aligned with the current
channel. Inspired by similarity-based self-supervised
learning~\cite{foumani2024series2vec} and domain-specific
similarity measures for time-series representation
learning~\cite{kara2025adats}, we introduce temporal
channel correlation as an additional pretraining target.

Let $\bm{h}_{t,s}\in\mathbb{C}^{A}$ denote the channel
vector across the antenna elements at snapshot $t$ and
subcarrier $s$. We consider four temporal lags,
$k\in\{1,2,4,8\}$, where $k$ denotes the separation
between two CSI snapshots. For each lag, the correlation
target is computed from the unmasked CSI sequence as
\begin{equation}
\rho_k =
\frac{1}{(T-k)S}
\sum_{t=1}^{T-k}\sum_{s=1}^{S}
\frac{|\bm{h}_{t,s}^{H}\bm{h}_{t+k,s}|^{2}}
{\|\bm{h}_{t,s}\|^{2}\,\|\bm{h}_{t+k,s}\|^{2}}.
\label{eq:c05_align}
\end{equation}
The quantity $\rho_k$ measures the alignment between
channel vectors separated by $k$ snapshots, averaged
over all valid snapshot pairs and subcarriers. It lies
in $[0,1]$ and is invariant to scalar amplitude and
common phase variations of nonzero channel vectors.
From a beamforming perspective, it represents the
average fraction of the optimal beamforming gain
retained when using a matched beamformer based on a
channel observation acquired $k$ snapshots earlier.

The visible-token embeddings are averaged and passed
through a linear layer with sigmoid activation to
predict the four correlation targets. The loss
$\mathcal{L}_{\mathrm{MLCC}}$ is computed as the
mean-squared error between the predicted and target
correlations.

\subsubsection{Cross-Temporal Contrastive Learning}

Although instantaneous CSI varies over time, neighboring
temporal segments may retain common propagation
characteristics \cite{10423834}. To encourage the encoder to capture
these characteristics, we construct positive pairs from
different temporal segments of the same CSI sequence,
rather than from augmentations of a single snapshot
as in ContraWiMAE~\cite{guler2025contrawimae}.

Each 16-snapshot sequence is divided into two
non-overlapping segments comprising snapshots $1$--$8$
and $9$--$16$. Each segment is normalized to unit mean
power and subjected to an independent random common
phase rotation. The segments are processed separately
by the same encoder, and their token embeddings are
averaged and passed through a two-layer projection head
with a hidden dimension of $128$, an output dimension
of $64$, and GELU activation between the two layers.

The contrastive loss $\mathcal{L}_{\mathrm{CTCL}}$
is computed using the symmetric InfoNCE objective with
cosine similarity and a temperature of $0.2$.
Segments from the same sequence form positive pairs,
while segments from different sequences within the
batch form negative pairs.

After pretraining, the decoder and both auxiliary heads
are discarded. Consequently, the additional pretraining
objectives introduce no additional encoder parameters
or computation during downstream inference.

\section{Experimental Setup}
\label{sec:protocol}

\subsection{Datasets and Pretraining Configuration}
\label{subsec:datasets_pretraining}

\subsubsection{Pretraining Datasets}
We consider two pretraining settings: an \emph{off-the-shelf} setting, which uses the pretrained checkpoints of each model, and a \emph{matched-pretraining} setting designed for a controlled comparison under the same pretraining data and budget. The off-the-shelf TempoWiMAE checkpoint is pretrained on 15 datasets from the public WiFo dataset collection~\cite{liu2025wifo}, comprising 144,000 train, 32,000 val, and 16,000 test samples. For the matched comparison, TempoWiMAE, WiFo, and LWM-Temporal are pretrained on the same subset of this dataset, namely D4, D7, D12, and D16. These datasets were generated with QuaDRiGa under 3GPP-compliant channel settings and cover carrier frequencies of 1.5, 2.5, 4.9, and 5.9~GHz, including urban and indoor environments under both LoS and NLoS conditions. Each sample contains 16 CSI snapshots, 32 subcarriers, and 32 antenna elements, resulting in an input tensor of size $16\times32\times32$. Together, the four datasets provide 36,000 training, 8,000 validation, and 4,000 test samples.

\subsubsection{Downstream Datasets}
\label{subsec:beam_loc_data}

We consider three datasets:

\noindent{\textbf{Channel estimation and prediction.}}
We generate an independent ray-traced dataset using
Sionna RT~\cite{hoydis2023sionna} in a dense urban environment
in Soho, London, similarly to \cite{beyraghi2026sitespecificmimochannelgeneration}. 
The base station employs a $4\times8$ planar antenna
array and operates over 32 subcarriers. Users move at
30~km/h, with CSI sampled every 0.5~ms. Each user
trajectory contains 96 snapshots. We extract 16-snapshot
windows from 1,000 users, yielding 800 training,
100 validation, and 100 test samples. Each sample has
the same dimensions as the matched pretraining data
($16\times32\times32$) but is generated in a different
propagation environment.

\noindent{\textbf{Cross-frequency beam prediction.}}
Paired CSI sequences at 3.5 and 28~GHz are generated
using Sionna RT in the same urban scene. The base station
employs a $4\times8$ uniform planar array.
The 3.5-GHz channel comprises 32 subcarriers spaced by
180~kHz, while the 28-GHz channel is represented by a
single subcarrier. The base station and user heights are
25.8~m and 1.5~m, respectively, with user distances
ranging from 27 to 100~m.

We consider
five combinations of user speed and snapshot interval:
30 and 60~km/h at 2~ms, 30 and 60~km/h at 20~ms,
and 60~km/h at 50~ms. Each trajectory contains 24
snapshots and provides one downstream sample. For each
configuration, 1,600 trajectories are used for training
and 200 for validation, with the remaining 7,152, 6,944,
5,454, 4,263, and 1,396 trajectories, respectively, used
for testing. All models and codebook sizes share the
same disjoint trajectory splits.

\noindent{\textbf{Vision-aided localization.}}
We use the localization dataset from the SoM2025
challenge~\cite{som2025challenge,liu2025wifo}, which provides
synthetic CSI and corresponding images in a cross-road
scenario with a 32-element uniform linear array. Since
the released test set does not include position labels,
evaluation is conducted on positions from the
600 labeled samples that are not used for training. The adaptation of geometry-aware
tubelet tokenization to the linear array and the evaluation
protocol are described in Section~\ref{subsec:loc_geometry}.

\subsubsection{Transfer Evaluation Settings}
\label{subsec:transfer evaluation settings}
We consider two transfer settings to assess the robustness
of the pretrained representations to changes in antenna
geometry and temporal sampling.

For antenna-geometry transfer, the base-station array
is increased from $4\times8$ to $8\times8$ elements,
resulting in CSI samples of size $16\times32\times64$.
For temporal-sampling transfer, the snapshot interval
is increased from 0.5~ms to 2~ms while retaining the
original antenna configuration. Both settings use the same propagation environment and
downstream objectives, retaining the downstream head
architectures without adapting the pretrained encoder.

\subsection{Model Comparison Protocol}
\label{sec:comparison_protocol}

We compare off-the-shelf checkpoints and matched pretraining, with supervised and label-efficiency controls. Pretrained encoders remain frozen; within each task, models share data splits, metrics, and head architectures adapted to native token layouts, while retaining their own preprocessing and tokenization. All models use PyTorch and a single NVIDIA RTX 6000 Ada GPU.

\begin{table*}[!t]
\centering
\caption{
Pretraining configurations and reconstruction NMSE
for the matched models and the off-the-shelf
TempoWiMAE checkpoint. Reconstruction NMSE is
model-specific and not directly comparable across
architectures.}
\label{tab:three_model_pretraining}
\scriptsize
\renewcommand{\arraystretch}{0.9}
\setlength{\tabcolsep}{3pt}
\begin{tabularx}{\textwidth}{l>{\raggedright\arraybackslash}X>{\raggedright\arraybackslash}X>{\raggedright\arraybackslash}X>{\raggedright\arraybackslash}X}
\toprule
\textbf{Setting / result} & \leavevmode{\textbf{TempoWiMAE, matched}} & \textbf{WiFo, matched} & \textbf{LWM-temporal, matched} & \leavevmode{\textbf{TempoWiMAE, off-the-shelf}} \\
\midrule
Pretraining data & \leavevmode{D4/D7/D12/D16} & D4/D7/D12/D16 & D4/D7/D12/D16 & \leavevmode{$16$ WiFo datasets (D1--D16), bucketed to $16\times32\times32$} \\
Train / validation samples & \leavevmode{$36{,}000$ / $8{,}000$} & $36{,}000$ / $8{,}000$ & $36{,}000$ / $8{,}000$ & \leavevmode{$135{,}000$ / $7{,}500$} \\
Trainable parameters & \leavevmode{$0.373$M ($0.21$M enc.)} & $0.36$M ($0.21$M enc.) & $0.152$M & \leavevmode{$0.373$M ($0.21$M enc.)} \\
Patch / tubelet & \leavevmode{$(4,4)$, tubelet $4$, $2\times2$ sub-arrays} & patch $4$, temporal patch $4$ & patch $(1,1)$ & \leavevmode{$(4,4)$, tubelet $4$, $2\times2$ sub-arrays} \\
Positional encoding & \leavevmode{factored sincos} & sincos, flattened & RoPE & \leavevmode{factored sincos} \\
Attention & \leavevmode{bias-factored T/S} & joint & dense $+$ sparse temporal routing & \leavevmode{bias-factored T/S} \\
Masking & \leavevmode{six-pattern hybrid, weights 0.20\slash 0.05\slash 0.50\slash 0.05\slash 0.15\slash 0.05, ratio $0.60$} & random\slash temporal\slash frequency, one per epoch, ratios $0.85$\slash $0.5$\slash $0.5$ & ratio $0.6$, exact per-sample budget & \leavevmode{as matched TempoWiMAE} \\
Epochs / batch size & \leavevmode{$25$ / $128$} & $25$ / $8$ & $25$ / $16$ & \leavevmode{$200$ / $128$} \\
\midrule
Average epoch time & \leavevmode{$12.6$~s} & $90.1$~s & $4\,986$~s & \leavevmode{$46.1$~s} \\
Total pretraining time & \leavevmode{$6.3$~min} & $37.5$~min & $34.6$~h & \leavevmode{$2.6$~h} \\
Final validation NMSE (dB) & \leavevmode{$-5.69$} & $-5.53$ & $-13.94$ & \leavevmode{$-7.08$} \\
\bottomrule
\end{tabularx}
\end{table*}

\subsubsection{Off-the-Shelf Comparison}
We include TempoWiMAE-Base as an internal reference configuration to assess the combined effect of geometry-aware tokenization and channel dynamics-aware pretraining. It retains the same encoder backbone, factored attention, and hybrid masking, but uses sequential antenna grouping and factored positional encoding without array-geometry decomposition, with masked CSI reconstruction as its sole pretraining objective. We denote TempoWiMAE and TempoWiMAE-Base by TW and Base, respectively; Base refers to the reference configuration, not the encoder size.

For the off-the-shelf comparison, we use the released WiFo-Tiny and LWM-Temporal checkpoints and our 200-epoch nano checkpoints of TempoWiMAE and TempoWiMAE-Base, trained on the same data and schedule (Table~\ref{tab:three_model_pretraining} describes TempoWiMAE). Both nano encoders and WiFo-Tiny contain about 0.21M encoder parameters, while LWM-Temporal contains 0.24M.

Each model retains its original pretraining data, configuration, and training procedure. The comparison therefore reflects the representations produced by the respective pretraining pipelines under their native settings.

\subsubsection{Matched-Pretraining Comparison}

TempoWiMAE, WiFo, and LWM-Temporal are pretrained for 25 epochs on the common dataset in Section~\ref{subsec:datasets_pretraining}, retaining their native architecture, preprocessing, tokenization, and objectives~\cite{liu2025wifo,alikhani2026lwmtemporal}. Table~\ref{tab:three_model_pretraining} summarizes the configurations.

\subsubsection{Supervised Control}
We include a supervised control to separate the benefit of self-supervised pretraining from the capacity of the TempoWiMAE architecture itself. For each downstream task, a TempoWiMAE-nano model with the same architecture is initialized with random weights and trained end-to-end using only the labeled data available for that task.

\subsubsection{Label-Efficiency Evaluation}
For channel estimation and prediction, heads are trained on nested subsets of 40, 80, 200, 400, and 800 labeled samples with unchanged validation and test sets.

\subsection{Downstream Tasks}
\label{sec:downstream_tasks}

We design a set of downstream evaluations to characterize
the spatial-frequency and temporal information retained
by the pretrained encoders, covering channel estimation,
channel prediction, future-slot cross-frequency beam
prediction, and vision-aided localization.

\subsubsection{Channel Estimation}
Each sample contains four CSI snapshots with 32 subcarriers and 32 antennas. Pilot CSI $\bm{H}_p$ is observed on every fourth subcarrier (8 of 32). All models use the same fixed linear interpolation $\bm{H}_{\mathrm{inter}}=I(\bm{H}_p)$ before native preprocessing. For TempoWiMAE, the full CSI estimate is
\begin{equation}
\widehat{\bm{H}}_{\mathrm{full}}
=
g_{\mathrm{CE}}\left(
f_{\bm{\theta}}\left(
\mathrm{RI}(\bm{H}_{\mathrm{inter}})
\right)\right),
\label{eq:channel_estimation}
\end{equation}
where $\mathrm{RI}(\cdot)$ is the real--imaginary representation, $f_\theta$ is the frozen encoder, and $g_{\mathrm{CE}}$ is the trainable head.

For channel estimation and prediction, we use lightweight
two-layer heads operating on individual encoder tokens.
The same head is used for both TempoWiMAE configurations
and WiFo, while its dimensions are adapted to the native
token layout of LWM-Temporal. For all models, the checkpoint
with the lowest validation NMSE is selected.

Channel estimation and prediction are evaluated using the normalized mean-squared error
(NMSE), defined as
\[
\mathrm{NMSE} =
\frac{1}{N}\sum_{n=1}^{N}
\frac{
\|\widehat{\bm{H}}^{(n)}-\bm{H}^{(n)}\|_F^2
}{
\|\bm{H}^{(n)}\|_F^2
},
\]
where $N$ denotes the number of evaluation samples.
The NMSE is averaged in the linear domain and reported
in decibels.

Channel estimation is also evaluated under the transfer
settings described in Section~\ref{subsec:transfer evaluation settings}.

\subsubsection{Channel Prediction}

We evaluate five combinations of observation length
and prediction horizon: $3\to1$, $2\to2$, $4\to1$,
$8\to1$, and $11\to1$, where the notation $T_p\to h$
denotes the number of observed and predicted snapshots,
respectively. All settings use the same underlying CSI
sequences and data splits. The prediction heads are
trained using NMSE, with equal weighting of the predicted
snapshots.

With a temporal tubelet length of four snapshots,
the $4\to1$ and $8\to1$ settings specifically assess
prediction across temporal-token boundaries.

\paragraph{Observation-History Sweep}
For each history length $k\in\{1,\ldots,15\}$, a separate downstream head predicts the next snapshot:

\begin{equation}
    \widehat{\bm{H}}_{k+1}
    =
    g_{\mathrm{H}}^{(k)}
    \left(
    f_{\bm{\theta}}
    \left(
    \mathrm{RI}(\bm{H}_{1:k})
    \right)
    \right),
    \qquad k=1,\ldots,15,
    \label{eq:history_sweep}
\end{equation}
where $g_{\mathrm H}^{(k)}$ is trained separately for each $k$.

\paragraph{Prediction-Depth Sweep}
This experiment evaluates prediction at increasing temporal distances while keeping the observed CSI fixed. The model always observes the first five snapshots, and the prediction depth is varied as $s\in\{1,\ldots,11\}$. For each value of $s$, a separate downstream head jointly predicts
\begin{equation}
    \widehat{\bm{H}}_{6:5+s}
    =
    g_{\mathrm{S}}^{(s)}
    \left(
    f_{\bm{\theta}}
    \left(
    \mathrm{RI}(\bm{H}_{1:5})
    \right)
    \right).
    \label{eq:depth_sweep}
\end{equation}
The reported score is computed only for the farthest
predicted snapshot, $\widehat{\bm{H}}_{5+s}$.
Thus, $s=1$ evaluates the prediction of $\bm{H}_6$,
while $s=11$ evaluates the prediction of $\bm{H}_{16}$. All future snapshots are predicted directly from the same five observed snapshots, without feeding previous predictions back to the model. The sweep therefore measures how prediction accuracy changes as the target moves farther into the future, without autoregressive error accumulation.

Channel prediction is also evaluated under the transfer settings described in Section~\ref{subsec:transfer evaluation settings}.

\subsubsection{Future-Slot Cross-Frequency Beam Prediction}

Given 3.5-GHz CSI, we predict the optimal 28-GHz transmit beam at the next time slot. With $N_{\mathrm{BS}}=S=32$, the channels are $\bm H_{3.5}(t)\in\mathbb C^{S\times N_{\mathrm{BS}}}$ and $\bm h_{28}(t)\in\mathbb C^{N_{\mathrm{BS}}}$.

We consider three discrete Fourier transform (DFT)
beamsteering codebooks $\{\bm{f}_b\}_{b=1}^{B}$, with
$B\in\{32,64,256\}$. For antenna element $n$, located at
column $c_n$ and row $r_n$, the beamforming vector is
defined as
\[
    f_b[n]=
    \frac{1}{\sqrt{N_{\mathrm{BS}}}}
    e^{j2\pi(\psi_b^{\mathrm{az}}c_n+
    \psi_b^{\mathrm{el}}r_n)},
\]
where $\psi_b^{\mathrm{az}}$ and $\psi_b^{\mathrm{el}}$
denote the azimuth and elevation spatial frequencies,
respectively. The three codebooks correspond to
half-bin-offset spatial-frequency grids of $8\times4$,
$16\times4$, and $32\times8$, providing progressively
finer angular sampling. The optimal beam index at time
$t$ is defined as
\begin{equation}
    b^{*}(t)
    =
    \arg\max_{b\in\{1,\ldots,B\}}
    \left|
    \bm{h}_{28}^{H}(t)\bm{f}_b
    \right|^{2}.
    \label{eq:optimal_beam}
\end{equation}

Given a sequence of $L=12$ consecutive 3.5-GHz CSI
snapshots sampled at $\Delta t\in\{2,20,50\}$~ms,
\begin{equation}
    \bm{H}_{3.5,t}^{(L)}
    =
    \left[
    \bm{H}_{3.5}(t-L+1),
    \ldots,
    \bm{H}_{3.5}(t)
    \right].
\end{equation}
the objective is to predict the optimal beam $b^{*}(t+1)$
at 28~GHz.

Encoder tokens are grouped into three four-snapshot segments and averaged over spatial-frequency dimensions. A two-layer gated recurrent unit (GRU) processes the resulting sequence, followed by a linear layer and softmax; the predicted beam is the highest-probability class.

The same classification head and feature extraction procedure
are used for all encoders. The heads are trained using
cross-entropy loss, with checkpoint selection based on
validation Top-1 accuracy. Test Top-1 accuracy is averaged
over five head initialization seeds for the main evaluation.
The results are reported in Section~\ref{subsec:beam_results}.

\subsubsection{Vision-Aided Localization}
\label{subsec:loc_geometry}

Following SoM2025~\cite{som2025challenge}, we estimate the transmitter position along a one-dimensional measurement line from CSI and an RGB image.

The localization dataset employs a 32-element uniform
linear array, which differs from the $4\times8$ planar
array used during matched pretraining. To accommodate
this geometry, TempoWiMAE uses a fixed antenna index
mapping that groups four adjacent antenna elements within
each tubelet while retaining the pretrained convolutional
embedding and positional encodings. This allows the encoder
to operate on a different array geometry without modifying
its parameters.

The CSI and image features are extracted using the frozen
wireless encoder and a frozen ImageNet-pretrained ResNet-18,
respectively. The two representations are projected onto a
common feature dimension, concatenated, and processed by a
lightweight regression head comprising three fully connected
hidden layers and a scalar output layer. The same regression
architecture is used for all compared encoders.
Performance is evaluated using the mean absolute position
error in meters, reported as the mean and standard deviation
over ten head initialization seeds. The results are reported
in Section~\ref{subsec:loc_results}.

\section{Results and Discussion}
\label{sec:results}

{\color{black}
We evaluate downstream performance, ablations, scaling, and transfer. End-to-end inference latency and throughput include data transfer, encoder, and task head, measured on the same GPU in FP32 with TF32 disabled at batch sizes 1 and 32, respectively, over 200 synchronized iterations after 50 warm-up iterations.

Latency is reported as the median and, where indicated,
the 95th percentile.
}

{\color{black}
\subsection{Channel Estimation and Prediction}
\label{section:CE and CP}

\noindent\textit{Channel estimation and label efficiency.}
Fig.~\ref{fig:label_fraction} shows that, under matched pretraining,
TempoWiMAE consistently achieves lower NMSE than the external pretrained baselines across the evaluated label budgets. Although end-to-end supervised training
achieves lower NMSE, the performance gap generally narrows as the labeled-data budget decreases.
For channel estimation, TempoWiMAE maintains competitive inference latency (Table~\ref{tab:cecp_main}).

\begin{figure*}[!t]
\centering
\IfFileExists{Figures/fig_label_fraction_c05.pdf}{\includegraphics[width=0.97\textwidth]{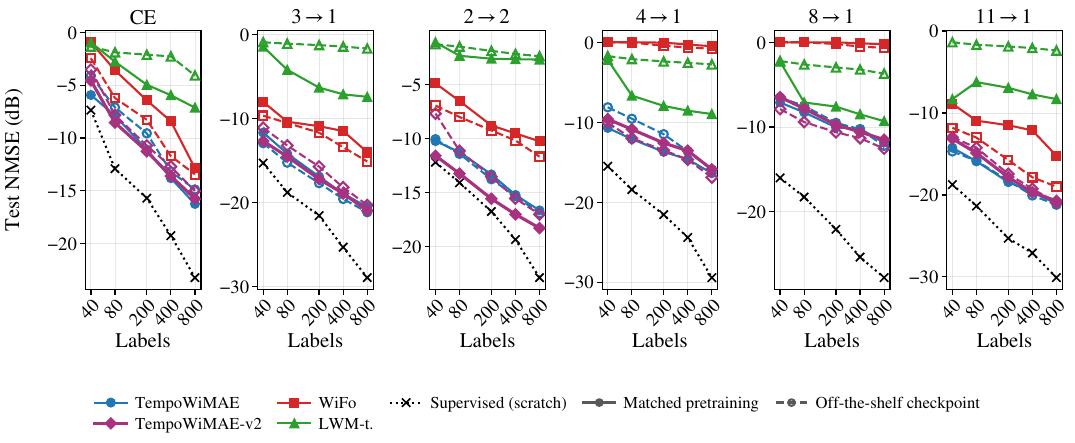}}{\fbox{\parbox[c][18mm][c]{0.85\linewidth}{\centering Figure image not embedded}}}
\caption{\textcolor{black}{
Test NMSE versus the number of labeled training samples.
Solid and dashed curves denote matched pretraining and
off-the-shelf checkpoints, respectively. The supervised
TempoWiMAE is trained end-to-end from scratch.
TempoWiMAE results use head seed 100.}}
\label{fig:label_fraction}
\end{figure*}

{
\noindent\textit{Fixed channel-prediction settings.}
The largest gains over WiFo occur at the temporal-token boundaries ($4\!\to\!1$, $8\!\to\!1$), consistent with Table~\ref{tab:attn}. TempoWiMAE improves $2\!\to\!2$ prediction by approximately 1.6~dB over TempoWiMAE-Base and remains comparable elsewhere.

As shown in Table~\ref{tab:cecp_main}, the inference time of TempoWiMAE remains between $1.26$ and $1.53$~ms
across all six tasks. For longer observation sequences,
it combines lower NMSE with approximately $30\%$ lower
inference time than WiFo, while LWM-Temporal requires up
to $7.4$ times its inference time. The comparable inference
times of the two TempoWiMAE configurations confirm that
geometry-aware tubelet tokenization and channel
dynamics-aware pretraining introduce no appreciable
inference overhead.

\noindent\textit{Prediction-depth sweep.}
Fig.~\ref{fig:horizon} shows that TempoWiMAE achieves the lowest frozen-encoder NMSE across prediction depths, improving upon TempoWiMAE-Base by $0.7$--$2.4$~dB. The smaller gap after fine-tuning suggests that the extensions primarily improve information accessible from frozen representations.

}

\begin{figure}[!t]
\centering
\IfFileExists{Figures/fig_horizon_c05.pdf}{\includegraphics[width=\columnwidth]{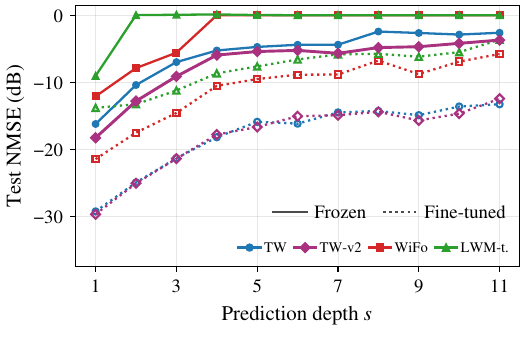}}{\fbox{\parbox[c][18mm][c]{0.85\linewidth}{\centering Figure image not embedded}}}
\caption{\textcolor{black}{
Prediction NMSE at depth $s$ given five observed snapshots.
Solid and dotted curves denote frozen and fine-tuned
encoders, respectively. TW and Base denote TempoWiMAE and TempoWiMAE-Base.}}
\label{fig:horizon}
\end{figure}

{\color{black}
\noindent\textit{Observation-history sweep.}
As shown in Fig.~\ref{fig:history_sweep}, increasing the
observation length does not necessarily lead to a monotonic
reduction in prediction error. For TempoWiMAE, the NMSE
increases at $k=4$, $8$, and $12$, where the prediction
target begins a new temporal token. Nevertheless, the model
maintains lower NMSE than WiFo and LWM-Temporal throughout
the sweep. Compared with TempoWiMAE-Base, the most
pronounced improvements occur with a single observed
snapshot and immediately after the temporal-token boundaries,
with gains of $2.1$--$3.0$~dB. These results suggest that
the proposed extensions improve the use of partially
observed temporal tubelets, although the boundary effect
remains present. Full fine-tuning reduces this effect across
the evaluated models. 
These results also suggest that architectural comparisons based on a single observation length may be sensitive to the alignment between the prediction target and temporal-token boundaries.
}

\begin{figure}[!t]
\centering
\IfFileExists{Figures/fig_history_c05.pdf}{\includegraphics[width=\columnwidth]{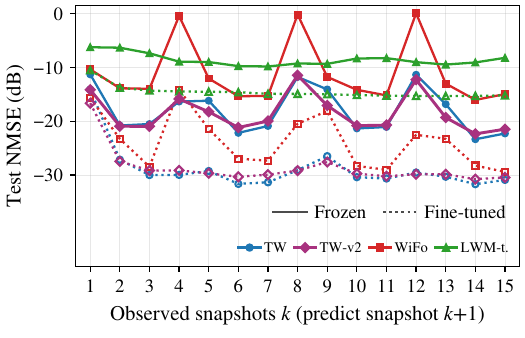}}{\fbox{\parbox[c][18mm][c]{0.85\linewidth}{\centering Figure image not embedded}}}
\caption{\textcolor{black}{
One-step-ahead prediction NMSE versus the number of
observed snapshots $k$, using frozen (solid) and
fine-tuned (dotted) encoders.}}
\label{fig:history_sweep}
\end{figure}

\begin{figure}[!t]
\centering
\IfFileExists{Figures/fig_masking_patterns_v2.pdf}{\includegraphics[width=\columnwidth]{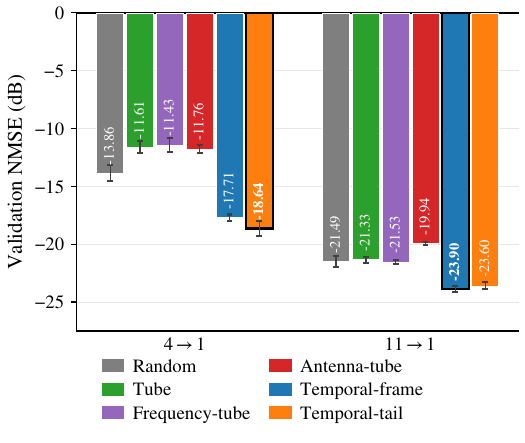}}{\fbox{\parbox[c][18mm][c]{0.85\linewidth}{\centering Figure image not embedded}}}
\caption{\textcolor{black}{
Masking-pattern ablation of TempoWiMAE with a mask ratio of 0.60. Validation NMSE is reported as
mean$\pm$standard deviation over three pretraining seeds.}}
\label{fig:mask_ablation}
\label{fig:masking_ablation}% alias used by the user-supplied text
\end{figure}

\begin{table}[!t]
\jrevon
\caption{
Channel estimation and prediction with 800 labeled samples:
test NMSE (dB), inference time, and throughput
(head seed 100).}
\label{tab:cecp_main}
\centering
\scriptsize
\setlength{\tabcolsep}{0pt}
\begin{tabular*}{\columnwidth}{@{\extracolsep{\fill}}lcccccc@{}}
\toprule
 & CE & $3\!\to\!1$ & $2\!\to\!2$ & $4\!\to\!1$ & $8\!\to\!1$ & $11\!\to\!1$ \\
\midrule
\multicolumn{7}{@{}l}{\textit{Test NMSE (dB)}} \\
TempoWiMAE & $-15.75$ & $\mathbf{-20.96}$ & $\mathbf{-18.27}$ & $-15.89$ & $-11.49$ & $-20.73$ \\
TempoWiMAE-Base & $\mathbf{-16.25}$ & $-20.53$ & $-16.64$ & $\mathbf{-16.37}$ & $\mathbf{-11.80}$ & $\mathbf{-21.08}$ \\
WiFo & $-12.87$ & $-14.00$ & $-10.26$ & $-0.48$ & $-0.23$ & $-15.23$ \\
LWM-Temporal & $-7.13$ & $-7.41$ & $-2.71$ & $-8.97$ & $-9.31$ & $-8.31$ \\
\midrule
\multicolumn{7}{@{}l}{\textit{Inference time (ms)}} \\
TempoWiMAE & $1.29$ & $1.30$ & $1.26$ & $1.28$ & $1.51$ & $1.53$ \\
TempoWiMAE-Base & $1.27$ & $1.25$ & $1.26$ & $1.22$ & $1.46$ & $1.53$ \\
WiFo & $1.17$ & $1.20$ & $1.18$ & $1.23$ & $2.21$ & $2.20$ \\
LWM-Temporal & $4.32$ & $4.33$ & $4.32$ & $4.38$ & $8.58$ & $11.30$ \\
\midrule
\multicolumn{7}{@{}l}{\textit{Throughput (samples/s)}} \\
TempoWiMAE & 21.3k & 22.9k & 23.0k & 22.2k & 17.5k & 17.6k \\
TempoWiMAE-Base & 21.8k & 23.0k & 23.0k & 23.3k & 18.6k & 18.0k \\
WiFo & 24.9k & 24.5k & 24.5k & 22.3k & 13.6k & 13.7k \\
LWM-Temporal & 625 & 626 & 624 & 352 & 97 & 73 \\
\bottomrule
\end{tabular*}
\end{table}

{\color{black}
\subsection{Future-Slot Cross-Frequency Beam Prediction}
\label{subsec:beam_results}

\noindent\textit{Beam prediction accuracy.}
Table~\ref{tab:beam_top1} shows that TempoWiMAE achieves
the highest Top-1 accuracy among the four pretrained
encoders across all 15 operating conditions, improving
upon TempoWiMAE-Base by approximately 3--4 percentage points on average across the three codebooks.
Statistical significance is assessed using paired resampling
over 4-m spatial cells, requiring the 95\% confidence
interval to exclude zero and an accuracy gain of at
least one percentage point.
The improvements over WiFo are significant in all 15
conditions and those over LWM-Temporal in nine.

These gains indicate that the frozen representations retain information useful for beam selection beyond CSI reconstruction and prediction.

\noindent\textit{Impact of codebook size and channel dynamics.}
Accuracy generally decreases for denser codebooks and longer snapshot intervals, reflecting finer angular resolution and greater temporal separation from the target.

The comparison with the label-free last-beam rule further
illustrates the role of temporal information. At short
snapshot intervals, the most recent 3.5-GHz beam provides
a reliable estimate of the next 28-GHz beam.
At $60$~km/h and a snapshot interval of $50$~ms, however,
TempoWiMAE improves upon this rule by 3.7--5.2 percentage
points, with statistically significant gains for the
32- and 256-beam codebooks. Although its average accuracy
across all operating conditions remains comparable to that
of the last-beam rule, the improvement at larger snapshot
intervals indicates the value of the learned representations
when channel variation between consecutive observations
becomes more pronounced.

\noindent\textit{Impact of the downstream head.}
Table~\ref{tab:beam_heads} examines whether beam-related
information remains accessible under different downstream
head architectures. TempoWiMAE consistently achieves
the highest accuracy across all evaluated heads and codebook
sizes, including the comparison with dimension-reduced raw
CSI. The advantage is particularly evident with the linear
head, whose accuracy remains within 3.8 percentage points
of the GRU head operating on the same pooled representation.
This indicates that the pretrained representation makes
beam-related information accessible without requiring a
complex nonlinear classifier.

TempoWiMAE requires approximately 1.6~ms per beam decision (Table~\ref{tab:beam_top1}), comparable to TempoWiMAE-Base; WiFo and LWM-Temporal require approximately 1.5 and 9.4 times its latency, respectively.

}

\begin{table*}[!t]
\jrevon
\caption{\textcolor{black}{
Future-slot cross-frequency beam prediction:
mean Top-1 accuracy over five head seeds,
inference time, and throughput. TW: TempoWiMAE; Base: TempoWiMAE-Base.}}
\label{tab:beam_top1}
\centering
\scriptsize
\renewcommand{\arraystretch}{0.92}
\setlength{\tabcolsep}{5pt}
\begin{tabular}{rrcccccccccccc}
\toprule
 & & \multicolumn{4}{c}{Top-1 accuracy (\%)}
 & \multicolumn{4}{c}{Inference time (ms)}
 & \multicolumn{4}{c}{Throughput (samples/s)} \\
\cmidrule(lr){3-6}\cmidrule(lr){7-10}\cmidrule(lr){11-14}
$v$ (km/h) & $\Delta t$ (ms)
& Base & TW & WiFo & LWM-t.
& Base & TW & WiFo & LWM-t.
& Base & TW & WiFo & LWM-t. \\
\midrule
\multicolumn{14}{l}{\textbf{$B=32$}} \\
30 & 2  & $83.4$ & $\mathbf{89.9}$ & $83.8$ & $87.0$ & $1.57$ & $1.62$ & $2.36$ & $14.77$ & 16.1k & 15.6k & 12.4k & 53 \\
60 & 2  & $83.4$ & $\mathbf{88.2}$ & $82.9$ & $85.2$ & $1.57$ & $1.58$ & $2.36$ & $15.03$ & 16.2k & 15.7k & 12.5k & 53 \\
30 & 20 & $79.9$ & $\mathbf{83.2}$ & $78.6$ & $80.1$ & $1.62$ & $1.58$ & $2.36$ & $15.03$ & 16.3k & 15.6k & 12.5k & 53 \\
60 & 20 & $76.2$ & $\mathbf{79.1}$ & $75.1$ & $76.4$ & $1.58$ & $1.58$ & $2.37$ & $15.05$ & 16.2k & 15.7k & 12.5k & 53 \\
60 & 50 & $76.2$ & $\mathbf{78.3}$ & $75.0$ & $76.0$ & $1.62$ & $1.58$ & $2.36$ & $15.05$ & 16.2k & 15.7k & 12.5k & 53 \\
\midrule
\multicolumn{14}{l}{\textbf{$B=64$}} \\
30 & 2  & $80.5$ & $\mathbf{85.8}$ & $80.5$ & $83.6$ & $1.60$ & $1.58$ & $2.36$ & $14.80$ & 16.1k & 15.7k & 12.4k & 53 \\
60 & 2  & $79.9$ & $\mathbf{83.8}$ & $79.3$ & $81.8$ & $1.58$ & $1.58$ & $2.36$ & $15.04$ & 16.1k & 15.7k & 12.5k & 53 \\
30 & 20 & $71.4$ & $\mathbf{74.0}$ & $70.7$ & $71.5$ & $1.58$ & $1.62$ & $2.38$ & $15.05$ & 16.2k & 15.6k & 12.4k & 53 \\
60 & 20 & $63.9$ & $\mathbf{66.6}$ & $63.2$ & $65.5$ & $1.63$ & $1.58$ & $2.37$ & $15.07$ & 16.1k & 15.6k & 12.5k & 53 \\
60 & 50 & $64.3$ & $\mathbf{66.0}$ & $63.0$ & $64.3$ & $1.60$ & $1.57$ & $2.38$ & $15.07$ & 16.1k & 15.7k & 12.4k & 53 \\
\midrule
\multicolumn{14}{l}{\textbf{$B=256$}} \\
30 & 2  & $72.1$ & $\mathbf{76.8}$ & $72.4$ & $75.7$ & $1.61$ & $1.58$ & $2.36$ & $14.83$ & 16.1k & 15.7k & 12.5k & 53 \\
60 & 2  & $70.2$ & $\mathbf{75.4}$ & $70.4$ & $73.9$ & $1.60$ & $1.63$ & $2.36$ & $15.04$ & 16.2k & 15.6k & 12.5k & 53 \\
30 & 20 & $61.6$ & $\mathbf{64.0}$ & $59.9$ & $63.0$ & $1.61$ & $1.63$ & $2.36$ & $15.06$ & 16.2k & 15.7k & 12.5k & 53 \\
60 & 20 & $52.8$ & $\mathbf{53.8}$ & $50.7$ & $53.7$ & $1.58$ & $1.58$ & $2.36$ & $15.07$ & 16.2k & 15.6k & 12.4k & 53 \\
60 & 50 & $54.9$ & $\mathbf{56.5}$ & $53.0$ & $55.4$ & $1.57$ & $1.58$ & $2.37$ & $15.06$ & 16.2k & 15.7k & 12.4k & 53 \\
\bottomrule
\end{tabular}
\end{table*}

\begin{table*}[!t]
\jrevon
\caption{\textcolor{black}{
Beam prediction with different downstream heads.
Accuracy is averaged over five operating conditions
and three head seeds. Inference costs are measured
at 30~km/h and 20~ms. TW: TempoWiMAE; Base: TempoWiMAE-Base.}}
\label{tab:beam_heads}
\centering
\scriptsize
\setlength{\tabcolsep}{4pt}
\begin{tabular}{@{}lccccccccccccccc@{}}
\toprule
 & \multicolumn{5}{c}{Top-1 accuracy (\%)} & \multicolumn{5}{c}{Inference time (ms)} & \multicolumn{5}{c}{Throughput (samples/s)} \\
\cmidrule(lr){2-6}\cmidrule(lr){7-11}\cmidrule(l){12-16}
 & Base & TW & WiFo & LWM-t. & Raw CSI & Base & TW & WiFo & LWM-t. & Raw CSI & Base & TW & WiFo & LWM-t. & Raw CSI \\
\midrule
\multicolumn{16}{@{}l}{\textit{Mean pooling $\to$ two-layer GRU} ($58{,}144/60{,}224/72{,}704$ trainable parameters for $B=32/64/256$)} \\
$B=32$ & $78.6$ & $\mathbf{83.6}$ & $77.6$ & $79.5$ & $80.9$ & $1.47$ & $1.48$ & $2.25$ & $14.87$ & $0.14$ & 17.7k & 17.5k & 13.2k & 53 & 86.6k \\
$B=64$ & $71.2$ & $\mathbf{75.2}$ & $69.9$ & $72.7$ & $72.5$ & $1.46$ & $1.48$ & $2.25$ & $14.87$ & $0.14$ & 17.6k & 17.6k & 13.2k & 53 & 86.2k \\
$B=256$ & $60.8$ & $\mathbf{65.6}$ & $59.8$ & $62.8$ & $60.2$ & $1.47$ & $1.47$ & $2.25$ & $14.87$ & $0.14$ & 17.8k & 17.6k & 13.2k & 53 & 87.2k \\
\midrule
\multicolumn{16}{@{}l}{\textit{Mean pooling $\to$ two-layer MLP} ($24{,}800/30{,}976/68{,}032$ trainable parameters for $B=32/64/256$)} \\
$B=32$ & $78.9$ & $\mathbf{83.5}$ & $77.0$ & $79.5$ & $82.3$ & $1.43$ & $1.45$ & $2.23$ & $14.78$ & $0.09$ & 17.9k & 17.8k & 13.3k & 53 & 101.2k \\
$B=64$ & $70.9$ & $\mathbf{75.2}$ & $69.7$ & $72.1$ & $73.7$ & $1.43$ & $1.45$ & $2.23$ & $14.82$ & $0.09$ & 17.9k & 17.8k & 13.4k & 53 & 99.0k \\
$B=256$ & $60.0$ & $\mathbf{64.7}$ & $58.7$ & $62.5$ & $61.6$ & $1.43$ & $1.45$ & $2.23$ & $14.82$ & $0.09$ & 18.0k & 17.7k & 13.3k & 53 & 101.4k \\
\midrule
\multicolumn{16}{@{}l}{\textit{Mean pooling $\to$ linear} ($3{,}104/6{,}208/24{,}832$ trainable parameters for $B=32/64/256$)} \\
$B=32$ & $75.8$ & $\mathbf{82.1}$ & $71.2$ & $70.3$ & $35.2$ & $1.43$ & $1.45$ & $2.23$ & $14.75$ & $0.07$ & 18.1k & 17.8k & 13.3k & 53 & 107.0k \\
$B=64$ & $66.5$ & $\mathbf{71.4}$ & $64.6$ & $61.7$ & $30.3$ & $1.43$ & $1.45$ & $2.23$ & $14.77$ & $0.07$ & 18.0k & 17.9k & 13.3k & 53 & 106.5k \\
$B=256$ & $56.6$ & $\mathbf{63.5}$ & $54.9$ & $56.4$ & $22.6$ & $1.43$ & $1.44$ & $2.23$ & $14.76$ & $0.07$ & 18.1k & 17.9k & 13.4k & 53 & 106.3k \\
\bottomrule
\end{tabular}
\end{table*}

\subsection{Vision-Aided Localization}
\label{subsec:loc_results}

{\color{black}
Table~\ref{tab:localization} summarizes the localization
performance and inference cost of the pretrained models.
TempoWiMAE achieves the lowest mean position error,
with a statistically significant improvement over
LWM-Temporal, while its performance is comparable to
WiFo and TempoWiMAE-Base.
An improvement is considered statistically significant
when the 95\% confidence interval, estimated by paired
resampling over the 15 spatial groups, excludes zero
and the error reduction is at least 0.2~m and 5\%.
Given the difference
between the antenna geometries used for pretraining and
localization, these results indicate that the learned
spatial representations remain effective when transferred
from a planar to a linear array without encoder adaptation.

In terms of computational efficiency, TempoWiMAE achieves
an end-to-end inference time of 2.16~ms, including image
feature extraction. This is comparable to WiFo and
approximately 11.5 times lower than that of LWM-Temporal.
The results demonstrate that TempoWiMAE supports
multimodal downstream tasks with low inference latency,
even under changes in antenna geometry.
}

\begin{table}[!t]
\jnewon
\caption{\textcolor{black}{
Vision-aided localization under cross-array transfer:
position error (mean$\pm$std over ten head seeds)
and end-to-end inference cost.}}
\label{tab:localization}
\centering
\scriptsize
\setlength{\tabcolsep}{4pt}
\begin{tabular}{@{}lccc@{}}
\toprule
\jnew{Encoder} & \jnew{Error (m)} & \jnew{Inference time (ms)} & \jnew{Throughput (1/s)} \\
\midrule
\jnew{TempoWiMAE} & \jnew{$\mathbf{2.74}\pm0.33$} & \jnew{$2.16$ ($2.22$)} & \jnew{4.2k} \\
\jnew{TempoWiMAE-Base} & \jnew{$2.80\pm0.47$} & \jnew{$2.10$ ($2.17$)} & \jnew{4.2k} \\
\jnew{WiFo} & \jnew{$2.99\pm0.34$} & \jnew{$2.17$ ($2.23$)} & \jnew{3.4k} \\
\jnew{LWM-Temporal} & \jnew{$3.63\pm0.30$} & \jnew{$24.83$ ($24.97$)} & \jnew{31} \\
\bottomrule
\end{tabular}
\end{table}

\subsection{Architecture and Pretraining Ablations}
\label{subsec:ablations}
\label{subsec:pretraining_diag}

{\color{black}
We investigate the effects of attention topology, positional encoding, and masking strategy through
controlled ablation studies with frozen encoders.

\noindent\textit{Attention topology.}
Table~\ref{tab:attn} shows that the benefit of factored
attention is most pronounced in the $4\to1$ and $8\to1$
settings, where prediction requires extrapolation beyond
the observed temporal tubelets. Most of the improvement
is obtained by factorizing the encoder, with further gains
when factorization is also applied to the decoder. Since
the decoder is discarded after pretraining, the latter
result indicates that its attention structure also
influences the quality of the learned encoder
representations. These findings support the proposed
separation of temporal and spatial-frequency interactions,
particularly when prediction cannot rely on information
within the same temporal tubelet. The improvements are
achieved without increasing the number of trainable
parameters and with only a modest inference overhead.
}

\begin{table*}[!t]
\caption{\textcolor{black}{
Attention and positional-encoding ablations of
TempoWiMAE (tiny, 25 pretraining epochs).
Validation NMSE (dB) and average inference cost
across six tasks.}}
\label{tab:attn}
\centering
\scriptsize
\setlength{\tabcolsep}{6pt}
\begin{tabular*}{\textwidth}{@{\extracolsep{\fill}}llcccccccc}
\toprule
Attention & Position & $3\!\to\!1$ & $2\!\to\!2$ &
$4\!\to\!1$ & $8\!\to\!1$ & $11\!\to\!1$ & CE & \jchg{Time (ms)} & \jchg{Thr. (1/s)}\\
\midrule
joint + joint & factored & \jchg{$-20.45$} & \jchg{$-17.63$} & \jchg{$-7.77$} & \jchg{$-10.35$} & \jchg{$-22.43$} & \jchg{$-18.06$} & \jchg{$1.08$} & \jchg{21.9k} \\
joint + joint & flat & \jchg{$-19.44$} & \jchg{$-16.45$} & \jchg{$-0.17$} & \jchg{$-0.92$} & \jchg{$-20.33$} & \jchg{$-17.30$} & \jchg{$1.08$} & \jchg{21.9k} \\
factored + joint & factored & \jchg{$-20.64$} & \jchg{$-18.22$} & \jchg{$-16.53$} & \jchg{$-16.40$} & \jchg{$-21.98$} & \jchg{$-17.78$} & \jchg{$1.23$} & \jchg{19.6k} \\
factored + factored & factored & \jchg{$-22.04$} & \jchg{$-19.15$} & \jchg{$-17.65$} & \jchg{$-17.03$} & \jchg{$-22.61$} & \jchg{$-18.40$} & \jchg{$1.23$} & \jchg{19.6k} \\
factored + factored & flat & \jchg{$-19.68$} & \jchg{$-18.60$} & \jchg{$-17.86$} & \jchg{$-18.94$} & \jchg{$-21.89$} & \jchg{$-17.64$} & \jchg{$1.23$} & \jchg{19.6k} \\
\bottomrule
\end{tabular*}
\end{table*}

\begin{table*}[!t]
\caption{\textcolor{black}{
Scaling of TempoWiMAE under matched and off-the-shelf
pretraining. Test NMSE (dB) with 800 labels and a single
seed. Inference costs are averaged over five tasks.}}
\label{tab:zoo_prediction}
\centering
\scriptsize
\setlength{\tabcolsep}{5pt}
\begin{tabular*}{\textwidth}{@{\extracolsep{\fill}}lccccccccc@{}}
\toprule
Size & $D$ & Encoder & $3\!\to\!1$ & $2\!\to\!2$ & $4\!\to\!1$ & $8\!\to\!1$ & $11\!\to\!1$ & \jchg{Time (ms)} & \jchg{Thr. (1/s)} \\
\midrule
\multicolumn{10}{@{}l}{\jrev{\textit{Matched pretraining ($25$ epochs, $36$k samples)}}} \\
nano & $64$ & $0.21$M & \jchg{$-20.96$} & \jchg{$-18.27$} & \jchg{$-15.89$} & \jchg{$-11.49$} & \jchg{$-20.73$} & \jchg{$1.36$} & \jchg{20.7k} \\
tiny & $96$ & $0.68$M & \jchg{$-21.15$} & \jchg{$-18.59$} & \jchg{$-18.44$} & \jchg{$-13.43$} & \jchg{$-22.29$} & \jchg{$1.22$} & \jchg{19.3k} \\
little & $128$ & $1.21$M & \jchg{$-22.93$} & \jchg{$-19.96$} & \jchg{$-20.28$} & \jchg{$-17.31$} & \jchg{$-24.81$} & \jchg{$1.22$} & \jchg{18.6k} \\
small & $256$ & $4.77$M & \jchg{$-26.40$} & \jchg{$-22.22$} & \jchg{$-22.71$} & \jchg{$-20.25$} & \jchg{$-27.57$} & \jchg{$1.23$} & \jchg{11.6k} \\
base & $512$ & $18.98$M & \jchg{$-28.09$} & \jchg{$-23.12$} & \jchg{$-24.35$} & \jchg{$-19.18$} & \jchg{$-28.63$} & \jchg{$1.26$} & \jchg{4.5k} \\
\midrule
\multicolumn{10}{@{}l}{\jrev{\textit{Off-the-shelf pretraining ($200$ epochs, sixteen WiFo datasets, $144$k samples)}}} \\
\jrev{nano} & \jrev{$64$} & \jrev{$0.21$M} & \jrev{$-21.12$} & \jrev{$-17.76$} & \jrev{$-19.17$} & \jrev{$-14.49$} & \jrev{$-21.43$} & \jrev{$1.36$} & \jrev{20.7k} \\
\jrev{tiny} & \jrev{$96$} & \jrev{$0.68$M} & \jrev{$-19.18$} & \jrev{$-16.18$} & \jrev{$-16.96$} & \jrev{$-15.95$} & \jrev{$-20.03$} & \jrev{$1.22$} & \jrev{19.3k} \\
\jrev{little} & \jrev{$128$} & \jrev{$1.21$M} & \jrev{$-20.92$} & \jrev{$-18.11$} & \jrev{$-20.14$} & \jrev{$-14.78$} & \jrev{$-22.24$} & \jrev{$1.22$} & \jrev{18.6k} \\
\jrev{small} & \jrev{$256$} & \jrev{$4.77$M} & \jrev{$-24.00$} & \jrev{$-21.08$} & \jrev{$-21.52$} & \jrev{$-18.11$} & \jrev{$-25.07$} & \jrev{$1.23$} & \jrev{11.6k} \\
\jrev{base} & \jrev{$512$} & \jrev{$18.98$M} & \jrev{$-26.93$} & \jrev{$-23.68$} & \jrev{$-22.66$} & \jrev{$-19.68$} & \jrev{$-27.12$} & \jrev{$1.26$} & \jrev{4.5k} \\
\bottomrule
\end{tabular*}
\end{table*}

\begin{table*}[!t]
\caption{\textcolor{black}{
Transfer across antenna geometries and temporal sampling
intervals. Test NMSE (dB), mean$\pm$std over three seeds.
TempoWiMAE uses one pretrained checkpoint.}}
\label{tab:transfer}
\centering
\scriptsize
\setlength{\tabcolsep}{6pt}
\begin{tabular*}{\textwidth}{@{\extracolsep{\fill}}llcccc@{}}
\toprule
Task & Input & \jrev{TempoWiMAE} & TempoWiMAE-Base & WiFo & LWM-temporal \\
\midrule
\multicolumn{6}{@{}l}{\textbf{A. Grid transfer}: main dataset with an $8\times8$ array, $32$ subcarriers $\times$ $64$ antennas} \\
CE & $4\times32\times64$ & \jrev{$-15.46\pm0.03$} & $\mathbf{-16.18\pm0.24}$ & $-12.83\pm0.10$ & $-7.01\pm0.26$ \\
$3\!\to\!1$ & $3\times32\times64$ & \jrev{$-17.66\pm0.11$} & $\mathbf{-18.11\pm0.30}$ & $-12.58\pm0.20$ & $-0.28\pm0.00$ \\
$2\!\to\!2$ & $2\times32\times64$ & \jrev{$\mathbf{-14.45\pm0.28}$} & \jchg{$-12.86\pm0.25$} & $-9.50\pm0.01$ & $-0.24\pm0.02$ \\
$4\!\to\!1$ & $4\times32\times64$ & \jrev{$\mathbf{-14.32\pm0.13}$} & \jchg{$-13.30\pm1.70$} & $-0.05\pm0.00$ & $-0.23\pm0.01$ \\
$8\!\to\!1$ & $8\times32\times64$ & \jrev{$\mathbf{-10.52\pm0.05}$} & \jchg{$-9.79\pm1.01$} & $0.00\pm0.00$ & $-0.19\pm0.01$ \\
$11\!\to\!1$ & $11\times32\times64$ & \jrev{$-20.25\pm0.11$} & $\mathbf{-20.45\pm0.13}$ & $-15.00\pm0.39$ & $-0.21\pm0.02$ \\
\midrule
\multicolumn{6}{@{}l}{\textbf{B. Temporal transfer}: main dataset at $2$~ms spacing} \\
CE & $4\times32\times32$ & \jrev{$-14.12\pm0.07$} & $\mathbf{-15.07\pm0.21}$ & $-9.32\pm0.12$ & $-6.38\pm0.73$ \\
$3\!\to\!1$ & $3\times32\times32$ & \jrev{$\mathbf{-14.36\pm0.06}$} & \jchg{$-10.85\pm0.38$} & $-6.43\pm0.11$ & $-2.12\pm0.04$ \\
$2\!\to\!2$ & $2\times32\times32$ & \jrev{$\mathbf{-10.61\pm0.12}$} & \jchg{$-7.26\pm0.40$} & $-4.55\pm0.02$ & $-1.65\pm0.01$ \\
$4\!\to\!1$ & $4\times32\times32$ & \jrev{$\mathbf{-10.31\pm0.14}$} & \jchg{$-8.47\pm0.40$} & $-0.41\pm0.02$ & $-3.67\pm0.02$ \\
$11\!\to\!1$ & $11\times32\times32$ & \jrev{$\mathbf{-13.95\pm0.12}$} & \jchg{$-10.74\pm1.04$} & $-8.39\pm0.14$ & $-2.76\pm0.05$ \\
\bottomrule
\end{tabular*}
\end{table*}

{\color{black}
\noindent\textit{Positional encoding.}
Table~\ref{tab:attn} further shows that factored positional
encoding improves all evaluated tasks under joint attention,
with the largest gains occurring at temporal-token
boundaries. This suggests that explicitly distinguishing
temporal positions from spatial-frequency coordinates
facilitates the learning of channel evolution. When
combined with factored attention, its additional benefit
is smaller and varies across tasks, as both mechanisms
already distinguish the temporal and spatial-frequency
dimensions. Nevertheless, factored positional encoding
improves four of the six evaluated tasks under factored
attention, supporting its inclusion in TempoWiMAE without introducing additional trainable parameters.
}

{\noindent\textit{Masking strategy.}
As shown in Fig.~\ref{fig:masking_ablation}, temporal-frame
and temporal-tail masking consistently yield the lowest
prediction errors across the two evaluated settings.
By removing complete temporal regions, these strategies
encourage the model to reconstruct missing CSI from
observations at different time instances rather than
relying primarily on spatial-frequency correlations
within individual snapshots. In contrast, channel
estimation is less sensitive to the choice of masking
pattern, consistent with its stronger reliance on
spatial-frequency information. These observations motivate
the proposed hybrid masking strategy, which prioritizes
temporal masking while retaining other patterns to expose
the encoder to diverse missing-data structures.
}

{\subsection{Model Scaling and Transferability}

\noindent\textit{Model scaling.}
Table~\ref{tab:zoo_prediction} shows that increasing encoder  capacity improves prediction accuracy across all five tasks, although not monotonically for the $8 \to 1$ setting. Under matched pretraining, all encoder sizes share the same data and epoch budget. While batch-one inference latency remains comparable, throughput decreases with model capacity, making the nano configuration a favorable accuracy-efficiency trade-off.

Increasing the pretraining budget, however, does not yield equally 
consistent gains. Although the nano configuration generally benefits 
from more pretraining data and longer training, these improvements 
do not consistently extend to larger configurations.
}

{\color{black}
}

{
\noindent\textit{Antenna-geometry transfer.}
Table~\ref{tab:transfer} evaluates transfer to a larger array. Geometry-aware tokenization preserves local $2\times2$ antenna groups, while sinusoidal positional encoding accommodates expanded spatial dimensions. TempoWiMAE achieves lower NMSE than WiFo and LWM-Temporal across all tasks and remains comparable to TempoWiMAE-Base, demonstrating transfer without encoder adaptation.

\noindent\textit{Temporal-sampling transfer.}
Longer snapshot intervals increase channel variation between observations. TempoWiMAE achieves the lowest NMSE across prediction tasks, with larger gains over TempoWiMAE-Base than at the original interval, while channel estimation remains comparable. This is consistent with channel dynamics-aware pretraining, which encourages learning correlations across temporal separations.
}

{\color{black}
\section{Conclusion}
\label{sec:conclusion}

This paper presented TempoWiMAE, a self-supervised
wireless foundation model that incorporates antenna
geometry and channel dynamics into spatiotemporal
representation learning. Controlled ablations established
the importance of separating temporal and spatial-frequency
interactions, particularly when prediction crosses
temporal-token boundaries. 
Our results revealed that prediction accuracy depends on the alignment between observation windows and temporal tokenization, and that
increasing the observation history does not necessarily improve it. This highlights the importance of evaluating wireless foundation models across multiple observation lengths. 

The frozen encoder outperformed
the external pretrained baselines in channel estimation
and prediction, achieved the highest beam prediction
accuracy among the evaluated pretrained models, and
remained competitive in vision-aided localization.
The beam prediction gains over the last-beam rule were
most evident at longer snapshot intervals. The results further demonstrated the transferability
of the learned representations across antenna
configurations and temporal sampling intervals, with
low inference latency. 

The residual degradation we observed at temporal-token boundaries suggests that fixed-length temporal tokenization remains a limitation. Future work could investigate strategies to further mitigate this effect, the individual effects of geometry-aware tokenization
and channel dynamics-aware pretraining and their
generalization across additional propagation environments.
}

\end{document}